# Public warnings elicit little precaution against Bitcoin’s quantum vulnerability

Yulin Liu[1]*

[1]Quantum Economics AI Lab; Zurich, Switzerland.

*Corresponding author. Email: yulin@quantecon.ai

**Abstract:** Many major risks require large numbers of individuals to act on their own before disaster strikes, yet whether warnings lead to action is hard to observe directly. Once a quantum computer can break Bitcoin’s signatures, coins whose public keys are already on the ledger can be stolen. As of September 2026 about 7.16 million coins, 36% of the supply, were in this position, while moving them to a new address costs a single transaction fee and the benefit goes entirely to the holder. We treat six quantum-risk events in 2024–2026 as natural experiments; two of them drew unusually intense public attention. Neither the two high-attention events nor the others were followed by any detectable increase in protective migration of exposed keys, and pooling all six rules out effects larger than 0.11 percentage points. By contrast, a vulnerability disclosure specific enough that holders could tell whether their own wallets were affected raised migration in a cohort of potentially affected keys to about three times its contemporaneous counterfactual. About 60% of exposed coins show on-chain evidence of current control, and block space is not the bottleneck. The gap between public attention and observable precaution is large.

Many large-scale risks share a common structure: the potential harm is large, its timing is uncertain, and prevention requires many dispersed individuals to act before disaster arrives (*1–3*). People tend to be underprepared for such risks. Low-probability, high-loss disasters often go uninsured, and residents of floodplains seldom buy flood insurance (*4*, *5*); an interview study after the Equifax data breach likewise found that few people took protective steps even when they knew they might be affected (*6*). Society’s main tool against these risks is warning: scientific findings, expert assessments, and regulatory advisories. How far warnings translate into action, however, is hard to test directly. Existing evidence comes mainly from surveys, laboratory experiments, or data aggregated by region and year after a disaster, such as insurance take-up in communities after a flood (*4*, *7–9*). In these settings individual exposure is hard to measure precisely, protective actions cannot be observed one by one, and warnings tend to accumulate gradually (as in the string of announcements early in a pandemic), so it is difficult to say from which day people were “warned.”

The quantum threat to Bitcoin offers a rare natural experiment. Bitcoin establishes ownership with elliptic-curve digital signatures, and on a sufficiently large quantum computer Shor’s algorithm can recover a private key from its public key (*10*, *11*). Once the public key controlling a coin has appeared on the ledger, as it has for early pay-to-public-key (P2PK) outputs, for reused addresses, and for every Taproot output, the coin is under long-term exposure and could be taken outright on “Q-day,” the day a quantum computer able to break Bitcoin’s signatures appears (*12–16*). Coins for which only a hash of the public key has been published are, by contrast, protected by the hash function until they are spent. Over the past two years the threat has quickly become concrete. Google’s Willow processor achieved quantum error correction below the surface-code threshold for the first time (*17*); the estimated number of physical qubits needed to break 2048-bit RSA fell below one million (*18*); and a March 2026 estimate found that solving the 256-bit elliptic-curve discrete logarithm used by Bitcoin would require fewer than 500,000 physical qubits running for a few minutes (*19*). Meanwhile, Bitcoin developers merged two migration proposals into the official Bitcoin Improvement Proposal (BIP) repository as drafts. BIP-360 defines a new output type with no public-key spending path (*16*). BIP-361 proposes restricting legacy-signature spends in phases: transfers to quantum-vulnerable addresses would be barred first, and five years after activation legacy-signature spends would have to carry a quantum-resistant “rescue” proof, with coins lacking such a proof becoming unspendable (*20*).

Three features make this setting well suited to testing whether warnings induce protective action. First, exposure can be measured exactly, coin by coin and key by key. Second, an effective protective action is available today, is cheap, and benefits only the holder: moving the coins to a new address whose public key has never been revealed removes the long-term exposure. No protocol upgrade is needed, just an ordinary transaction, which at a fee rate of 10 satoshis ($10^{-8}$ BTC) per virtual byte (the virtual byte is Bitcoin’s unit of transaction size) costs about US$1 to 2. Migrating is cheap; waiting is risky. When an attack capability will appear is uncertain, and it may not be announced when it does (*20*). If many holders then tried to migrate or sell at once, limited block space would create queues and soaring fees, and falling prices and stalled migration could feed on each other (*21*). Third, every event has a public release date that can be traced to the day and lined up with on-chain behavior day by day, and attention data let us check which of them actually drew public attention (see below).

We use the full history of the Bitcoin ledger, from the genesis block in January 2009 to 22 September 2026: 968,000 blocks, 1.44 billion transactions, 3.67 billion spendable transaction outputs (3.50 billion of them already spent), and 1.55 billion addresses. Following every output from creation to spending, we ask three questions. (i) Did quantum-risk warnings prompt exposed keys to migrate? (ii) Who holds the exposed coins, and can those holders be reached? (iii) If holders were willing to migrate, would there be enough block space? We find that the warnings produced no detectable change in behavior, and the null is precise enough to rule out any response of practical importance. In the same data, a vulnerability disclosure that pointed to specific wallets, so that holders could tell whether they were affected, produced a clear response. A large share of exposed coins belongs to holders who are still active. Block space is not the constraint; behavior is.

## Scale of exposure and salience of the warnings

We map the 1.55 billion Bitcoin addresses to the public keys or scripts that control them (hereafter “keys”) and record when each key’s public key was first revealed on chain (materials and methods). On the freeze date, 22 September 2026, coins with revealed public keys totaled 7.16 million BTC, 35.6% of the supply at the time and roughly US$620 billion at that day’s price, spread across 99.2 million unspent outputs and 13.99 million keys (Fig. 1, A and C). This measure is broadly in line with industry estimates of 30 to 34% of supply (*20*, *22*); the difference comes mainly from our counting as exposed all Taproot outputs and those nested segregated witness (SegWit) outputs whose public keys have appeared in witness data. Over two years of frequent warnings, the exposed stock rose rather than fell, from 6.18 million BTC (31.3%) in September 2024 to 7.16 million (Fig. 1A and fig. S1).

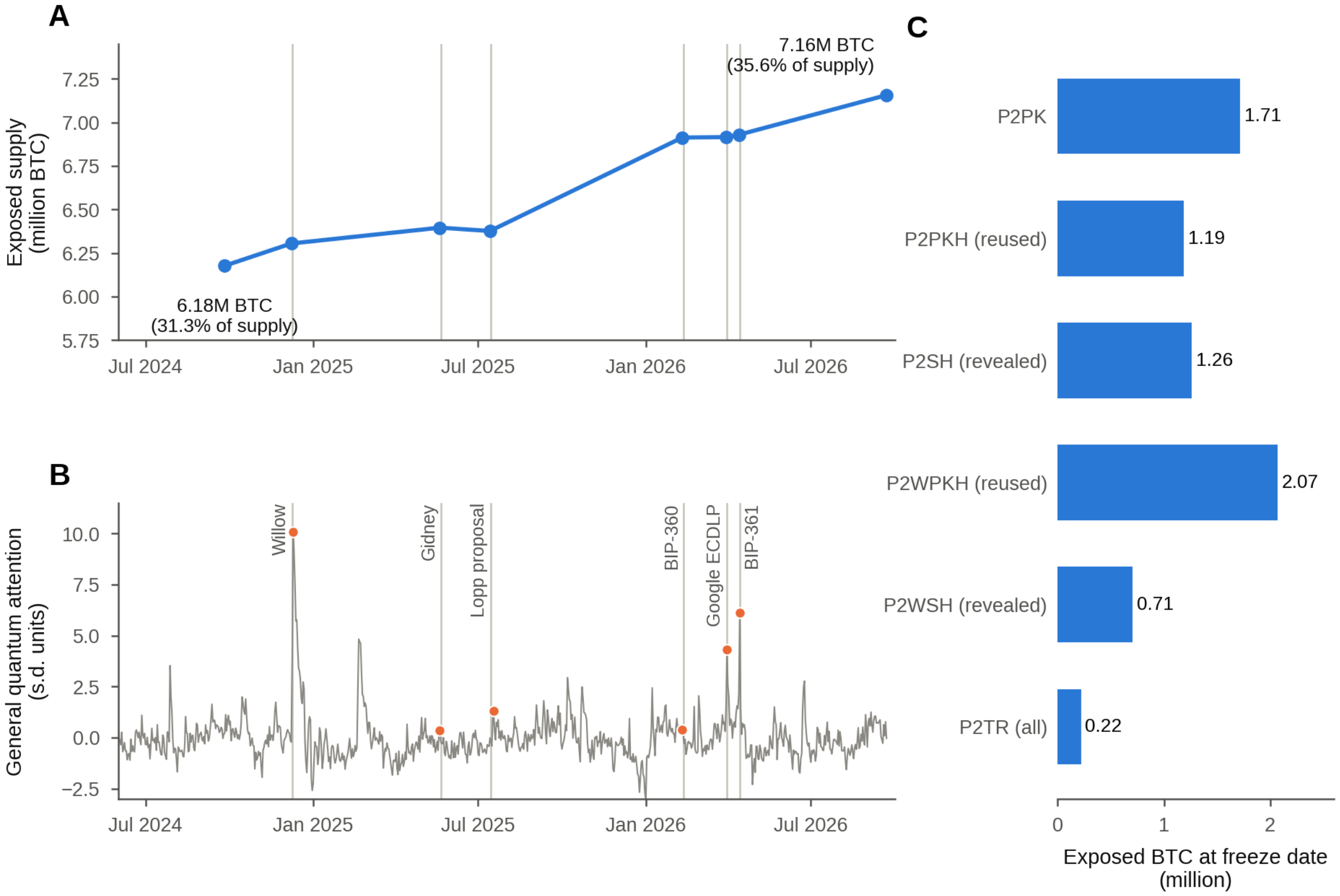

**Fig. 1. Scale of exposure and salience of the warnings.** (**A**) Stock of bitcoin whose public keys have been revealed on chain (legacy exposed and Taproot groups combined) on each snapshot date; percentages are shares of the total supply at the time. Gray vertical lines mark the six quantum-risk events. Points are snapshots taken on the day before each event and at the start and end of the period; the connecting lines are only a visual guide. Changes in the stock reflect both new exposure and outflows and cannot be used to judge event effects (see Fig. 2). (**B**) Daily general quantum attention: the first principal component of page views of four quantum-related Wikipedia articles and the share of GDELT cryptocurrency coverage that mentions quantum (dominated by Wikipedia page views; see materials and methods), standardized against the median of the same weekday over the previous four weeks. Orange points mark the peak within the $[-2, +7]$-day window of each event (empirical $P$ values use the 8-day window starting on the event day; see materials and methods). The merge of BIP-361 fell on World Quantum Day, so that day’s peak cannot be attributed to the proposal itself. The spike in February 2025 came from the release of Microsoft’s Majorana 1 chip (19 February); Bitcoin-specific quantum attention did not rise with it, and it is not treated as an event. (**C**) Exposed coins on the freeze date (22 September 2026) by output script type. P2PKH and P2WPKH are addresses whose public keys have been revealed by spending or reuse; P2SH and P2WSH are those whose redeem scripts have been revealed; all Taproot (P2TR) outputs count as exposed.

We study six quantum-risk events between December 2024 and April 2026 (table S1). Three are scientific or hardware advances: the Willow announcement, Gidney’s RSA resource estimate, and Google’s estimate for the elliptic-curve discrete logarithm. Three are governance milestones: the release of the quantum migration proposal by Lopp and coauthors (later numbered BIP-361), the merge of BIP-360, and the merge of BIP-361. All dates come from primary sources. Public attention to the events varied widely. A general quantum-attention index built from Wikipedia page views and global news data (*23*) rose by 10.1 and 4.3 standard deviations at the Willow announcement and at the release of the Google estimate (empirical $P < 0.005$), and Bitcoin-specific quantum attention also rose significantly at the Google estimate ($P = 0.005$). None of the other four events produced a rise in attention attributable to the event itself; the peak in general attention on the day BIP-361 was merged came from World Quantum Day, which fell on the same date (Fig. 1B, table S1, and materials and methods). We therefore call Willow and the Google estimate the two high-attention events and treat the other four as broader scientific and governance risk signals: only for the former can we confirm that they reached the public.

## Migration of exposed keys unchanged by public warnings

For each event we take a snapshot of all keys on the day before the event and compare protective migration over the following 30 days between the exposed group, whose public keys have been revealed, and a control group of keys still protected by a hash. We use the strictest definition of protective migration: transferring pre-event balances to a hash-protected address that has never appeared on chain before, and whose public key therefore cannot have been revealed; funds sent to exchanges do not count. A transfer to a new address may be the holder’s own migration or a payment to a recipient who uses a new address, and the two cannot be told apart on chain. Routine payments cancel out between the exposed and control groups, and the results are unchanged under four stricter definitions that exclude payments (supplementary text S2). Keys belonging to exchanges and custodians are removed beforehand (*24–26*). The sample is limited to active keys holding at least 0.01 BTC before the event and having received funds in the previous 12 months, which gives about 420,000 to 540,000 exposed keys and 2.68 million to 2.94 million control keys per event. One holder may control several keys, so these figures count keys, not people. We balance the two groups with coarsened exact matching (*27*) on balance, coin age, script type, year of first appearance, recent inflows, and number of unspent outputs, and estimate effects with a stacked event-study difference-in-differences design (*28*). Because the gap between the groups drifts slowly over time, we repeat the same comparison on 29 placebo dates far from any event, use the placebo dates close in time to estimate each event’s counterfactual baseline, and obtain $P$ values and confidence intervals from the distribution of placebo estimates by randomization inference (*29*).

On average the exposed group moves about 1.4% of its pre-event balance to new addresses every 30 days. This is the baseline rate of migration, and the warnings did not change it (Fig. 2A and fig. S2). Pooled over the six events, the 30-day effect is +0.008 percentage points (90% interval −0.048 to +0.107; $P = 0.86$). No single event is significant at the 5% level, and the signs disagree: after the Willow announcement the exposed group migrated slightly less than the control group (−0.22 percentage points, $P = 0.10$), and after the merge of BIP-360 slightly more (+0.23 percentage points, $P = 0.07$). The two high-attention events together give −0.059 percentage points (90% interval −0.176 to +0.161; $P = 0.45$), and the other four give +0.042 percentage points (−0.031 to +0.177; $P = 0.48$). Even signals that drew unusual attention produced no detectable response. In calendar time, neither high-attention event lies above the band of placebo residuals (fig. S3). The null is not a matter of low statistical power. The upper end of the interval, 0.11 percentage points, is only 8% of the baseline rate and about 6% of the effect of the public Randstorm disclosure (see below). We assess the null against two substantively meaningful equivalence bounds: an effect as large as the baseline rate itself (+1.4 percentage points, a doubling of migration), and one quarter of the Randstorm disclosure effect (0.43 percentage points). Effects of either size are ruled out at the 90% confidence level (*30*, *31*).

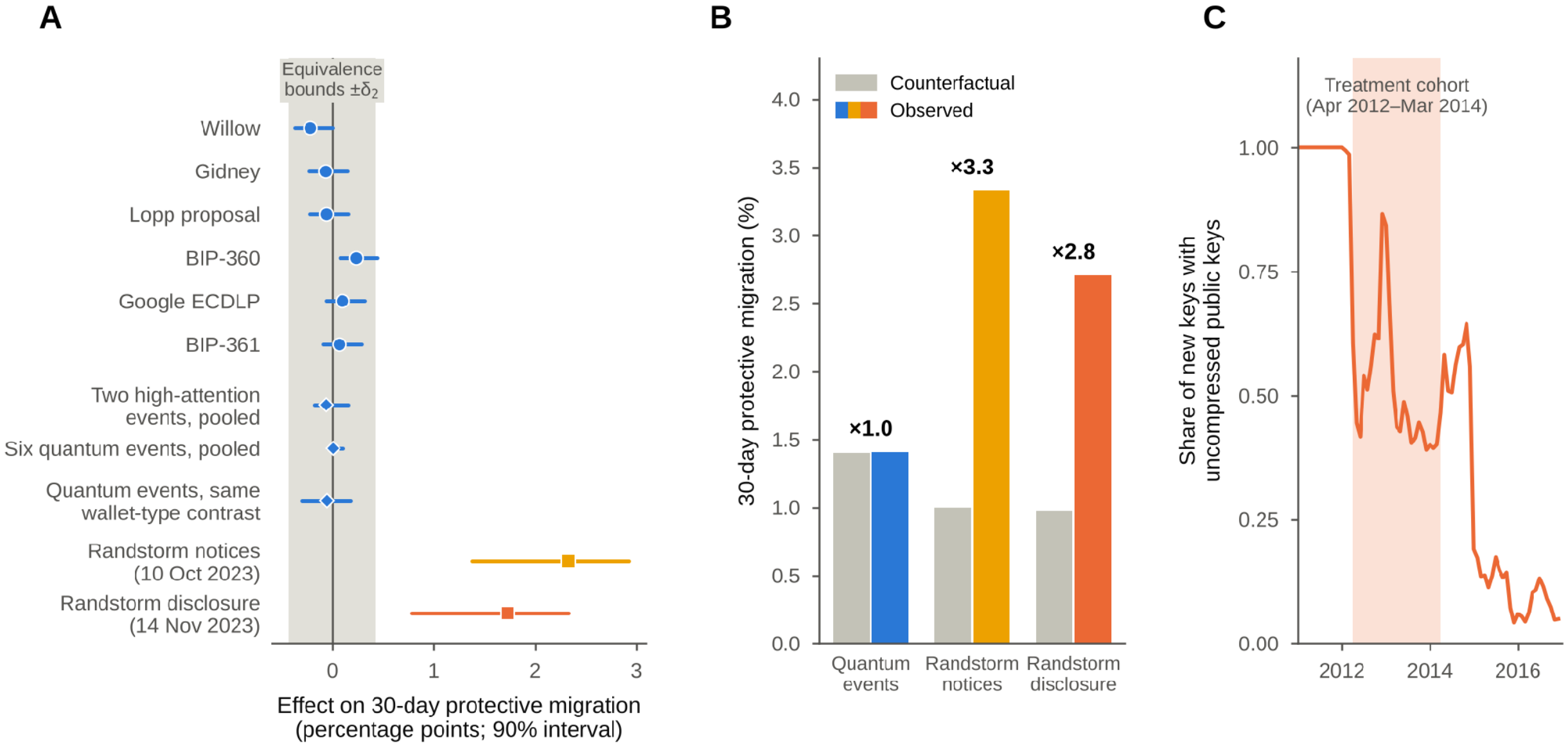

**Fig. 2. Quantum-risk events did not change protective migration, whereas the Randstorm disclosure raised it markedly.** (**A**) Difference-in-differences estimates of cumulative protective migration 30 days after each event (share of the pre-event balance moved to never-before-seen hash-protected addresses), keys equally weighted. Blue: estimates for the exposed group relative to matched controls for each of the six quantum-risk events, the pooled estimate for the two high-attention events (Willow and the Google estimate), the pooled estimate for all six, and the pooled estimate for the quantum events from the uncompressed-versus-compressed contrast used in the positive control. Yellow and orange: the Randstorm notices (10 October 2023) and the public disclosure (14 November 2023). Horizontal bars are 90% randomization-inference intervals, based on 29 placebo dates in 2024–2026 for the quantum events and on 59 contemporaneous placebo dates in 2022–2024 for Randstorm. The gray band shows the equivalence bounds $±δ_2$ (one quarter of the Randstorm disclosure effect). (**B**) Observed and counterfactual (observed minus estimated effect) 30-day migration rates; the numbers give their ratio, averaged over the six events for the quantum events. (**C**) Share of uncompressed public keys among exposed keys first seen in each month of 2011–2016; shading marks the Randstorm treatment cohort (April 2012 to March 2014). Each quantum event involves about 420,000 to 540,000 exposed keys. The Randstorm cohort contains 38,785 keys with uncompressed and 44,716 with compressed public keys; the main estimate, defined in the same way as the placebo estimates, uses the 1,533 and 1,349 of them with inflows in the previous 12 months.

The result holds across specifications (table S2 and figs. S4 and S5). A 7-day window, coin weighting, looser definitions of protective migration, counting only coins held before the event, a hazard model of first migration, and alternative placebo pools and time weights all fail to produce a positive response. With coin weighting the point estimate is in fact negative, driven mainly by large holders moving funds around the time of Willow. Splitting by balance, no stratum shows a positive effect, and keys holding 10 to 100 BTC migrate slightly less (−0.22 percentage points). Taproot keys do not respond either (+0.11 percentage points, $P = 0.50$). The events also differ in the channel through which a warning might work. The three scientific or hardware advances change judgments about the risk. The Lopp proposal and BIP-361 would restrict spending of coins that have not migrated, which attaches a cost to inaction. BIP-360 signals that a better migration target is coming, which should, if anything, encourage waiting. No response followed any of the three kinds of event (the +0.23 percentage points after BIP-360 runs against waiting but stays within placebo variation).

## A clear response to a wallet-specific vulnerability alert

A null could also mean that on-chain holders ignore security information of any kind. To test this, we use a positive control. In autumn 2023 the security firm Unciphered disclosed the “Randstorm” vulnerability: the BitcoinJS library used by a number of browser wallets in 2011–2015 had a flawed random number generator, so that the private keys of some of these wallets could be guessed. The firm published a brief notice on 10 October and began notifying potentially affected users by email and text message (*32*); on 14 November it released the technical details and said it had alerted millions of users (*33*). Unlike the quantum threat, Randstorm could be exploited right away, concerned only particular wallets, and let holders work out whether it applied to them.

We use the public-key format to build a cohort of keys enriched for potentially affected wallets. Since version 0.6 in March 2012, Bitcoin Core has generated compressed public keys by default, so new keys that still used uncompressed public keys after that date came mostly from other wallet software, including the affected browser wallets. On chain, the share of uncompressed public keys drops sharply after 2012 and drops again around the time the affected library went out of use (Fig. 2C). The treatment group consists of exposed keys first seen between April 2012 and March 2014 that use uncompressed public keys; the control group consists of exposed keys from the same period that use compressed ones. The counterfactual comes from 59 contemporaneous placebo dates in 2022–2024 chosen by the same rule (materials and methods). In the 30 days after the public disclosure, protective migration in the treatment group exceeded that in the control group by 1.73 percentage points (90% interval 0.78 to 2.33; 3.4 standard deviations above the placebo estimates; randomization $P = 0.017$, the smallest value attainable with 60 dates), or 2.8 times the contemporaneous counterfactual level (Fig. 2B). The response began before the public disclosure. Taking 10 October, when Unciphered began notifying users, as the event date, the 30-day effect is 2.32 percentage points (1.38 to 2.92; 4.6 standard deviations; $P = 0.017$), 3.3 times the counterfactual level. The two windows do not overlap, and migration continued after the public disclosure (fig. S6 and supplementary text S6). The treatment group includes unaffected wallets, and some affected wallets may fall into the control group; such misclassification biases the intention-to-treat estimate toward zero, so the response of truly affected wallets may be larger. Almost all of the response consists of whole-balance moves of the kind made when switching wallets. In the 30 days after the disclosure, treatment-group keys with recent activity initiated 64 protective-migration transactions; 62 of them swept the entire balance to new addresses, and by amount only 1.5% later went to exchanges or was consolidated (supplementary text S2). For comparison, the same uncompressed-versus-compressed contrast applied to the six quantum warnings gives a pooled effect of −0.05 percentage points ($P = 0.76$; Fig. 2A), and a shock not aimed at particular wallets, the collapse of the FTX exchange, produced no positive response in this contrast either (−0.67 percentage points, $P = 0.15$; table S2). Wallets defined by the same cohort rule did not respond to the quantum events, yet within weeks they migrated markedly more when faced with a risk that was specific to their own wallets and could be exploited right away.

## Inaction as rational waiting

The null could also be rational. A holder who thinks Q-day is far off, or who plans to migrate once and for all after post-quantum signatures are deployed, is not necessarily wrong to sit still for now. But waiting adds no protection: BIP-360 itself introduces no post-quantum signatures and guards only against long-term exposure of public keys, and that layer of protection is available today by moving coins to an unused hash address (*16*). Migration is also extremely cheap. At 10 satoshis per virtual byte, a single-input migration transaction costs about 2,000 satoshis, only 0.2% of 0.01 BTC (the sample threshold); at 100 satoshis per virtual byte it is 2%, and for someone holding 1 BTC it is about than 0.02% (supplementary text S5). A 2024 expert survey put the probability that a quantum computer able to break RSA-2048 within 24 hours appears within 5 years at 5 to 14%, and within 10 years at 19 to 34% (*34*). Under many reasonable assessments of the risk, fees alone cannot explain inaction. Nor does the response track costs. For keys holding 10 to 100 BTC the cost of migrating is negligible, and they show no positive response either (table S2); many exposed holders went on transacting and paying fees after the warnings, yet still sent their change back to the original exposed address (see below). We cannot observe the operational risks of cold wallets or the cost of attention, so we do not claim that inaction is necessarily irrational. For waiting to make sense, however, three premises must hold, and each is doubtful. The first is that a public and timely warning will precede the attack capability. The authors of BIP-361 point out that an attacker could compute private keys, conceal the capability, and quietly move funds weeks or months later, so that Q-day might be noticed only much later (*20*). The second is that enough time will remain to migrate. Even if all block space were devoted to migration, moving every exposed coin would take 2 to 3 months, and with a quarter of block space close to a year (see below); in a run, fee bidding would squeeze out small holders first, and coordinating wallets, exchanges, and miners has historically taken years (*20*). The third is that a remedy will be available after the fact, for example proving ownership with the wallet seed and then moving the funds (*20*, *35*). For coins whose public keys are already exposed, however, such schemes require the private key to have been derived from the seed through a one-way function (as in hierarchical deterministic, or HD, wallets), and BIP-361 notes that no such proof can currently be constructed for P2PK outputs (*20*). More than half of the behaviorally unreachable coins come from early mining in 2009–2010 (see below) and cannot come from HD wallets.

Moving to a hash-protected address is not a permanent fix either. When the coins are spent again, the public key is briefly exposed while the transaction is being broadcast, and full protection depends on post-quantum outputs that have not yet been deployed (*16*, *19*). But this only means that a second migration may be needed later, again at the cost of one fee; it does not explain why holders skip even the step that removes long-term exposure. Randstorm provides the clearest contrast: when the risk was specific and imminent and holders could judge that their own wallets might be affected, migration in the same kind of wallets rose markedly within weeks. The trouble with quantum risk is that the signal that it is imminent may arrive together with the theft. Even if waiting is reasonable for each individual, the conclusion stands: voluntary migration will not be complete before quantum attack capability arrives.

## Exposure concentrated among reachable holders who have not migrated

If most exposed coins belonged to holders who had lost their private keys, the failure of warnings would be no surprise. We do not identify holders; instead, we use on-chain behavior to judge whether they can be reached. A holder who has spent in recent years can be prompted by wallet software at the next transaction, whereas coins with no activity for more than a decade are hard to reach through wallet software. We follow all legacy exposed coins on the day before the Willow announcement (6.20 million BTC) to the freeze date and divide them into mutually exclusive segments according to how each key actually behaved (Fig. 3A and materials and methods). Only 2.2% (137,000 BTC) were confirmed as migrated to protected addresses. Another 13.1% were spent, but to destinations that do not meet the migration criterion, mostly change returning to the original exposed key or transfers to other exposed addresses. Some 18.8% (1.17 million BTC) belong to individuals who have spent within the past three years, and so evidently still hold their private keys, but did not migrate; that is 8.5 times the amount migrated. Exchanges and custodians account for 25.7%. Behaviorally unreachable coins, whose last spend or last large receipt was more than ten years ago, make up at least 31.6%; of these, 1.1 million BTC come from early mining identified by the Patoshi pattern and possibly mined by Satoshi Nakamoto (*36*). Google’s quantum team estimates that dormant quantum-vulnerable coins may total as many as 2.3 million (*19*), close to our range of 1.77 million to 2.27 million, which depends on the dormancy threshold. The segments are insensitive to the choice of thresholds for “active” and “dormant” (horizontal bars in Fig. 3A).

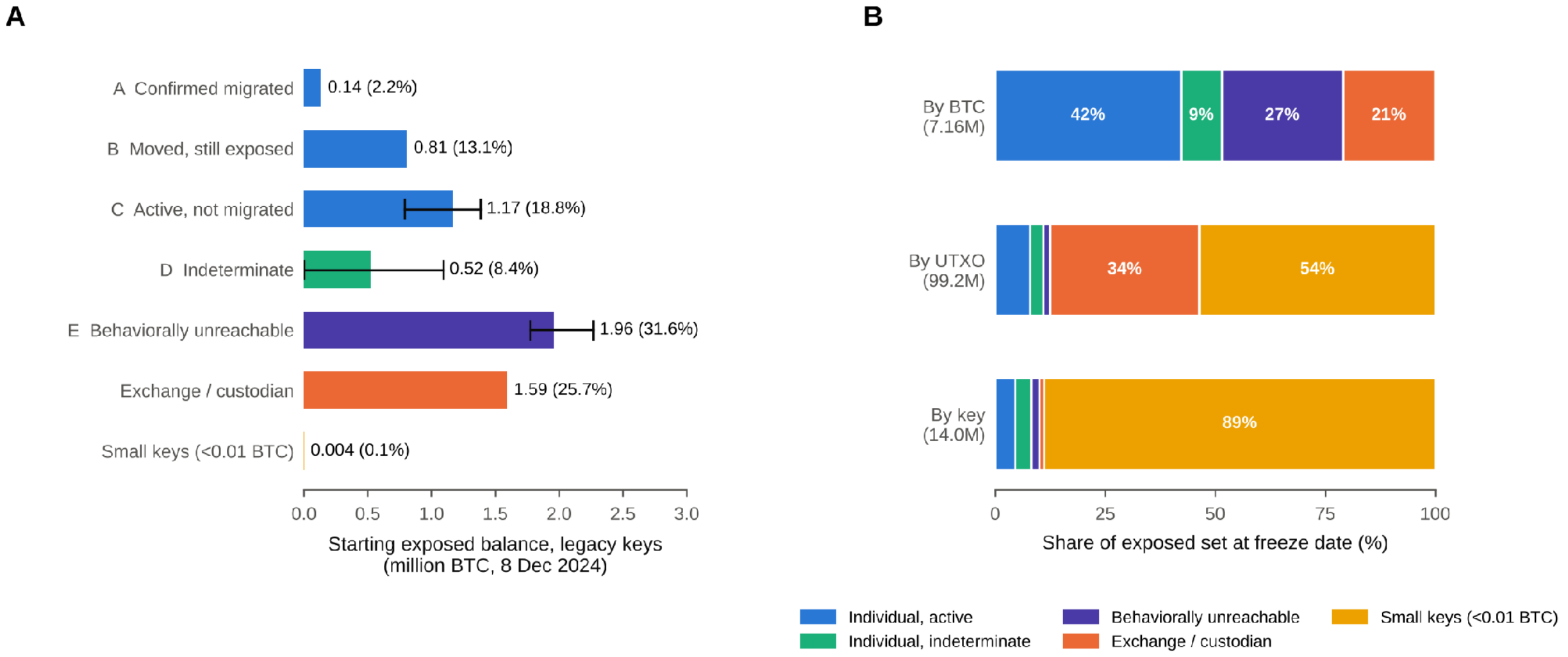

**Fig. 3. Who holds the exposed coins.** (**A**) All legacy exposed coins on the day before the Willow announcement (8 December 2024; 6.20 million BTC), divided into mutually exclusive segments by how each key behaved between then and the freeze date (22 September 2026); numbers are millions of BTC and shares. Main setting: keys that spent within the past 3 years are “confirmed active” (segment C), keys whose last spend or large receipt was more than 10 years ago are “behaviorally unreachable” (segment E), and those in between are “indeterminate” (segment D). Horizontal bars show the range of each segment when the activity window is set to 1, 3, or 5 years and the dormancy threshold to 5, 10, or 15 years (sensitivity to definitions, not statistical confidence intervals); the other segments do not depend on these thresholds. Colors match (B): holders in segments A to C all spent during the observation period and share the color of “confirmed-active individuals” in (B), but only the coins in segment C were still on the original keys on the freeze date, while those in A and B had been moved; segment D is “indeterminate” and segment E “behaviorally unreachable.” (**B**) Composition of the full exposed set on the freeze date (7.16 million BTC) by category, measured by coin value, by number of unspent transaction outputs (UTXOs; 99.2 million), and by number of keys (13.99 million).

Of the 2.65 million starting coins spent after Willow, only 9% went to fresh protected addresses, 49% returned to the original exposed key as change, and 34% went to other exposed addresses. Some 125,000 individual keys initiated transactions after Willow and still held 730,000 BTC at exposed addresses on the freeze date. These holders were clearly using their wallets and could afford fees; they simply did not choose to migrate. Meanwhile, new exposure kept appearing: of the legacy exposed stock on the freeze date, 1.91 million BTC came from keys that held no balance at the time of Willow, and another 180,000 BTC from keys that were then still hash-protected and revealed their public keys later.

On the freeze date, 42% of the 7.16 million exposed coins belonged to confirmed-active individuals, 21% to exchanges and custodians, and 27% to behaviorally unreachable keys (including 1.71 million BTC in P2PK outputs); 9% were indeterminate (Fig. 3B). Counting outputs gives a very different picture. Fifty-four percent of exposed outputs belong to small keys with balances below 0.01 BTC (12.44 million keys, 89% of exposed keys), which together hold only about 7,000 BTC; six in ten of these outputs are Taproot outputs, mostly outputs of a few hundred satoshis left by inscription-type transactions.

## Behavior, not block space, as the bottleneck

Migration requires writing every exposed output onto the chain as a transaction input. Calibrating the size of each type of input on actual transactions in the 31 days before the freeze date, we compute how long migration would take if a share $\alpha$ of block space were devoted to it (materials and methods). At $\alpha = 25\%$, confirmed-active individuals could move all their exposed coins in 17 to 28 days, and exchanges and custodians in 71 to 120 days. Excluding unreachable coins and small keys, all reachable exposed coins would take 98 to 162 days, and even counting all 99.2 million exposed outputs would take only 235 to 362 days (Fig. 4A). At 10 satoshis per virtual byte, the fees for migrating every exposed coin come to 847 to 1,303 BTC in total, less than 0.02% of the exposed value (fig. S7). Only if all 165 million outputs in the network had to move to post-quantum signatures, which are not yet deployed, would the time stretch to 1.4 to 1.8 years.

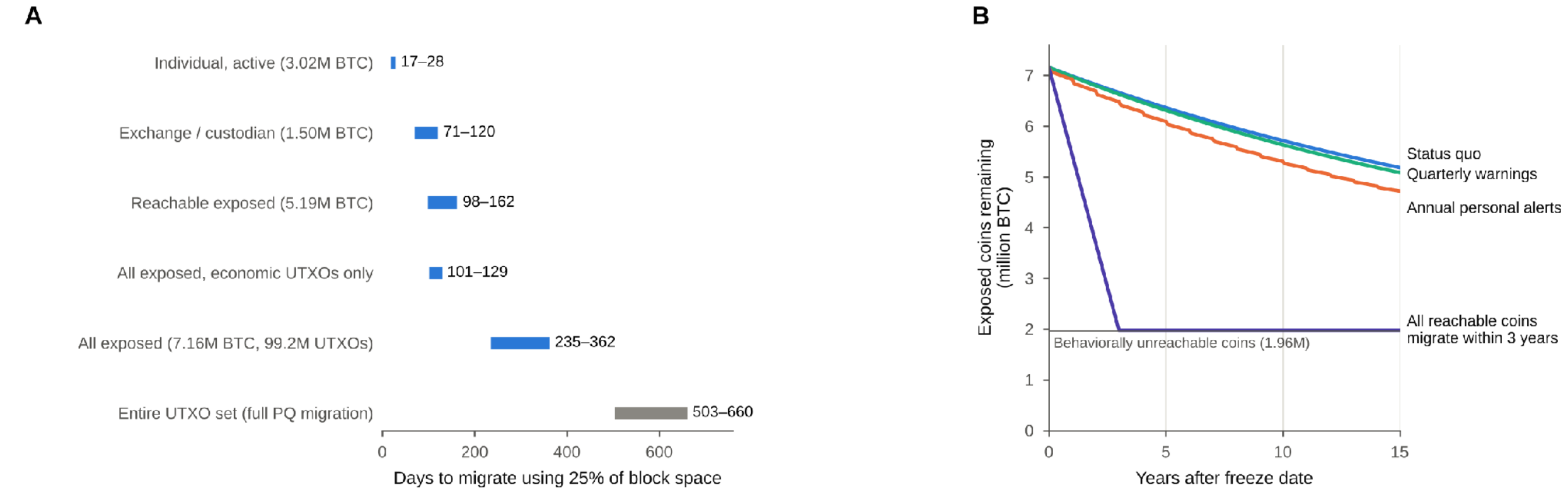

**Fig. 4. Physical capacity for migration versus the behavioral constraint.** (**A**) Days needed to migrate each subset if 25% of block space is devoted to migration. The lower end assumes that all outputs of a key are combined in one transaction and the upper end that each output is moved in its own transaction; input sizes are calibrated on actual transactions in the 31 days before the freeze date. Gray: migration of the entire set of unspent transaction outputs (UTXOs), including hash-protected coins, to post-quantum (PQ) outputs. (**B**) Exposed coins on the freeze date remaining under different scenarios (closed cohort, no new exposure). “Status quo” uses the migration rates observed during the study period; “quarterly warnings” uses the upper end of the 90% interval for the effect of the quantum warnings; “annual personal alerts” uses the effect of the Randstorm notices; the upper-bound scenario assumes that all reachable coins migrate within three years. The horizontal line marks behaviorally unreachable coins.

The behavioral constraint is far tighter. At the migration rates actually observed during the study period, 4.5% a year for confirmed-active individuals and 2.7% a year for exchanges and custodians, 80% of the exposed coins on the freeze date (5.71 million BTC) would still be exposed after 10 years and 72% after 15 years (Fig. 4B). If a warning as large as the events studied here arrived every quarter, with its effect set at the upper end of the interval, 79% would remain after 10 years. If an annual personalized alert matched the effect of the Randstorm notices (an optimistic assumption, since Randstorm warned of theft in the present while the quantum risk lies in the future), 74% would remain after 10 years: each alert moves only about 2% of balances, and 27% of the coins have no one who can be alerted. In the most optimistic upper-bound scenario, in which every reachable coin migrates within three years, 1.97 million BTC (27.5%) would still be exposed. Nearly all of them belong to behaviorally unreachable keys, beyond the reach of any alert delivered through wallet interaction.

## Discussion

These results point to a basic distinction in risk communication. The quantum warnings were public, addressed to everyone, and about the future. The Randstorm disclosure was also public, but it concerned particular wallets, holders could check whether it applied to them, the danger was immediate, and some holders were notified directly. Holders showed no detectable response to the former and migrated markedly more within weeks of the latter: migration appeared about two weeks after the individual notices began and continued for several weeks after the public disclosure (supplementary text S6). Our design cannot separate specificity, imminence, and direct notification. The results are consistent with their combination but cannot show that any one of them is the cause. Many of the holders who did not respond were transacting at the same time, so neither attention nor fees were binding, and the two high-attention events drew no response either, so the null cannot be put down to the events going unnoticed. This fits the predictions of psychological distance (*37*, *38*), present bias (*39*), and status quo bias (*40*, *41*), and it matches findings from cybersecurity research: targeted direct notifications can raise patching rates, but their overall effect is often limited by whether the notices actually reach the people responsible (*42–44*). Personalization alone is not enough. An interview study after the Equifax data breach found that most participants had heard of the breach, yet few checked whether they were affected and fewer still took protective action (*6*); Randstorm differed in that holders could confirm that the coins in their own wallets could be stolen right away. The expectation that the protocol will eventually deal with the problem for everyone may also encourage waiting, much like free riding in the theory of collective action (*45*, *46*); on-chain data cannot tell us whether holders actually hold this expectation. For the individual holder, however, waiting is not safe. Whoever can break the keys may not announce it, so Q-day may be noticed only after coins have been stolen (*20*); in the ensuing scramble, even with all block space devoted to migration, moving the exposed coins would take 2 to 3 months, and fees would soar (Fig. 4A). Migrating today costs a single transaction fee.

For Bitcoin, the results imply that voluntary migration will not clear the exposed set before any plausible Q-day. The problem therefore falls to the protocol layer, where every option has a cost. Under the status quo, without protocol intervention, about 2 million behaviorally unreachable coins (roughly US$170 billion at current prices) would remain exposed to theft by a cryptographically relevant quantum computer, and a theft could also shake the market. A sunset scheme of the BIP-361 kind would remove this risk, but legitimate holders who cannot produce a rescue proof would lose control of their assets (BIP-361 notes that no such proof can currently be constructed for P2PK outputs), and it touches Bitcoin’s core promise that the rules do not change. Compromises such as rate limits or recovery through zero-knowledge proofs require further design and consensus (*19*, *20*). We do not choose among these options, but the data quantify the trade-off.

The data suggest three measures likely to work better than public warnings. The first is defaults. Of the exposed coins spent after Willow, 49% went back to the original exposed key as change. If wallets placed change in a fresh hash address by default, this exposure would disappear without holders having to decide anything, much as default options determine participation in retirement savings plans (*41*). The second is personalized prompts at the moment of a transaction. Some 125,000 individual keys transacted after Willow yet still held 730,000 BTC at exposed addresses. These holders were using their wallets and had already paid fees; a wallet telling them at that moment that “this balance is exposed” would come closest to a Randstorm-style personal notice (*42–44*). The third is large custodial holders and credible deadlines. Exchanges and custodians hold 21% of exposed coins, and Coinbase moved a set of wallets to new addresses within a single day (about 790,000 BTC by our identification), saying that periodic migration helps reduce the long-term exposure of funds (*47*). With a quarter of block space, confirmed-active individuals could finish migrating in 17 to 28 days, so a deadline announced in advance and enforced in stages is feasible in terms of capacity. The roughly 1.96 million coins untouched for more than ten years are beyond the reach of any prompt delivered through wallets and can be dealt with only by protocol rules agreed in advance. The data also supply a parameter that the protocol debate (freeze unmigrated coins, or let them be stolen on Q-day) has so far lacked. On the freeze date about 4.5 million exposed coins showed on-chain evidence of current control or institutional custody (3.02 million with confirmed-active individuals and 1.50 million with exchanges and custodians), while about 2.6 million lacked evidence of recent control; this should not be read as meaning that they are ownerless or that their keys are lost (*14*, *20*).

The study has several limitations. First, on-chain data record behavior, not beliefs; “behaviorally unreachable” is a lower bound and does not mean the private keys are lost. Second, the labels for exchanges and custodians are incomplete, so some institutional wallets may remain in the individual sample and overstate the coins attributed to active individuals. Third, nested SegWit addresses cannot be linked to other addresses of the same public key, so the exposure of some holders may be understated. Fourth, the scenarios for remaining exposure extrapolate a closed cohort and leave out the exposure that keeps being created, so they are lower bounds on total exposure. Fifth, the unit of analysis is the key, not the person, and one holder may control several keys.

Beyond Bitcoin, digital infrastructure that relies on public-key cryptography broadly faces the task of migrating to post-quantum cryptography, and post-quantum signature standards have already been published (*21*, *34*, *48*). What sets Bitcoin apart is only that its migration progress is publicly visible. Our evidence shows that public warnings about a distant risk produced almost no observable protective action, even when the benefit of protection went entirely to the holder and the cost was low. What moved holders was a signal that was specific, imminent, and clearly their own; beyond such signals, protection depends on collective rules designed in advance (*49*).

**Acknowledgments:** We thank the participants of the Swiss Quantum Economics AI Workshop 2026 for their comments and feedback.

**Funding:** This research received no specific funding.

**Author contributions:**
Conceptualization: YL
Methodology: YL
Software: YL
Data curation: YL
Formal analysis: YL
Investigation: YL
Visualization: YL
Writing – original draft: YL

Writing – review & editing: YL

**Competing interests:** The author declares no competing interests.

**Data, code, and materials availability:** The raw on-chain data are from the public Google BigQuery Bitcoin dataset (*50*). All derived data and the frozen attention data are deposited at Harvard Dataverse (*51*). The analysis code is archived at Zenodo (*52*) and maintained at https://github.com/YulinLiu20/QuBTC; ledger-level intermediate tables (about 1.4 TB) are not deposited but can be rebuilt from (*50*) with this code. No new materials were generated in this study.

# Supplementary Materials

## Materials and Methods

### *1. Data*

All on-chain data come from the public Bitcoin dataset in Google BigQuery (the blocks, transactions, inputs, and outputs tables) (*50*) and cover the period from the genesis block to the freeze date, 22 September 2026 (UTC). Spends after the freeze date are treated as unspent. The sample period contains 1,444,829,084 transactions, 3.50 billion inputs, and 3.94 billion outputs, of which 268 million are unspendable OP_RETURN outputs. From these we build a full life-cycle table for every transaction output (3.67 billion outputs, of which 3.50 billion spent and 165 million unspent) and a summary table for 1.55 billion addresses. Checks: unspent outputs total 20,088,304 BTC, a difference of 23 BTC from the theoretical issuance of 20,088,281 BTC; all five block-level reconciliation checks pass; and no dates are missing from the sample period. All intermediate tables and queries were kept in BigQuery; the tables used in the analysis have been exported as Parquet files and deposited at Harvard Dataverse (*51*).

### *2. Definition of exposure and identification of keys*

Whether an unspent output can be attacked directly by a quantum computer depends on whether the secp256k1 public key controlling it (or the Taproot output key) has been revealed on chain, not on the address format as such (*13*, *14*). We therefore apply the following rules. (i) P2PK and bare multisig outputs carry their public keys in the output script and are always exposed. (ii) For P2PKH and P2WPKH addresses, the public key is revealed once any output of the address has been spent; from then on, all existing and newly received outputs at the address count as exposed. (iii) For P2WPKH nested in P2SH, the public key appears in the witness data, so the address is exposed from its first spend. (iv) Ordinary P2SH and P2WSH outputs count as exposed only once the redeem script or witness script has been revealed (that is, when the script hash is reused). (v) All Taproot outputs count as exposed, because the output key itself is on chain; neither script paths nor an unspendable internal key provide protection.

Flagging exposure requires only the event of a public key being revealed, not the key itself, so the absence of witness fields from the inputs table of the dataset does not affect the exposure flags. We assign each address a “key” identifier: the hash160 of the public key for P2PK, P2PKH, and P2WPKH (so that addresses of the same public key in the three formats are merged), the script hash for P2SH and P2WSH, and the output key for Taproot. Known limitations: BigQuery has no RIPEMD-160 function, so nested SegWit addresses cannot be merged with the native addresses of the same public key, and the compressed and uncompressed public keys of the same private key are treated as two keys.

On each snapshot date we divide keys with a positive balance into three groups: the legacy exposed group (L, exposed non-Taproot keys), the Taproot group (T), and the hash-protected control group (C, public key never revealed). The exposed stock on the freeze date is the sum of 6,938,516 BTC in group L and 217,965 BTC in group T; group C holds 12,928,883 BTC. Treating the Taproot group separately in the behavioral analysis is only a grouping choice and does not imply that Taproot outputs are free of quantum risk. The Schnorr signatures used by Taproot rest on the same secp256k1 discrete-logarithm problem as the elliptic curve digital signature algorithm (ECDSA), and switching to Schnorr offers no defense against quantum attack.

### *3. Snapshots, risk set, and removal of service providers*

For each event we take a snapshot at the close of the day before the event day ($t - 1$), recording each key’s balance, coin age, date of first appearance, date of last inflow, and number of unspent outputs. The risk set for the behavioral analysis consists of keys with at least 0.01 BTC at $t - 1$ and at least one inflow in the previous 365 days. Each event’s risk set contains about 420,000 to 540,000 exposed keys and 2.68 million to 2.94 million control keys. The unit of analysis is the key: one holder may control several keys, and all counts in the text are counts of keys.

Keys of exchanges and custodians are removed from the risk set and reported separately in the segment analysis. They comprise (i) proof-of-reserve addresses published by the exchanges themselves (OKX, Binance, and Bitfinex), extended by one hop under a common-input rule that uses only transactions whose inputs all belong to the same exchange and number no more than 1,000, for 1.44 million keys in total; (ii) keys with any address that has received more than 1,000 payments over its lifetime; (iii) 286 keys identified in the on-chain migration that Coinbase carried out on 22 November 2025 (each key sending at least 100 BTC, 791,000 BTC in total) (*47*); and (iv) 40 institutional keys (the Mt. Gox bankruptcy trustee, governments, custodians, funds, and companies) identified by manually auditing the 3,601 keys that sent at least 1,000 BTC in a single day. The audit accepted only sources that label the address explicitly or whose date and amount both match public reports. Large holders identified as individuals (for example, an early holder with about 80,000 BTC since 2011) stay in the sample; in the coin-weighted robustness analysis, all keys with large transfers are removed as a group. All institutional labels and their sources (URL, date, description of the evidence, and confidence) are listed in data S1 (exchange proof-of-reserve addresses) and data S2 (manually audited keys with large outflows), which are also part of the replication data (*51*).

### *4. Outcome variables*

We classify, transaction by transaction, every outflow of every key in the risk set on each day after the event. Change (an output whose key belongs to one of the transaction’s input keys) is not an outflow; when several input keys fund a transaction, outflows are allocated in proportion to the input amounts. Non-change outputs are assigned to mutually exclusive classes in the following order: to an exchange (y2); to an exposed destination (y0, including P2PK, bare multisig, and Taproot outputs and keys whose public keys were already revealed at the time of the transfer); to an unexposed destination with a key (y1 loose); and other nonstandard outputs. y1 mid additionally requires the receiving key to appear for the first time in that transaction. y1 strict further requires the receiving address to appear for the first time, to be of a hash type (P2PKH, P2WPKH, P2SH, or P2WSH), and to remain unspent for the following 30 days, which excludes funds merely passing through. Any outflow is y3. The version that counts only coins held before the event includes only transactions whose newest input was created on or before the snapshot date.

The main outcome is the cumulative y1-strict outflow within 30 days after the event as a share of the $t - 1$ balance (capped at 1), averaged with equal weight across keys; coin-weighted results are secondary. We weight keys equally because coin-weighted results are dominated by the fund movements of a few large keys (supplementary text S4) and do not represent the behavior of most holders. The outcome in the hazard model is the date on which cumulative y1-strict outflows first reach half of the $t - 1$ balance. We follow the transaction containing each y1-strict output, and where that output went next, for one hop; decompose y1 strict by transaction pattern and destination; and re-estimate with four stricter definitions (supplementary text S2).

### *5. Events, attention indices, and placebo dates*

The six main events, secondary events, positive controls, and confounding events are listed in table S1. All dates come from primary sources (first public release of a paper, merge records in code repositories, official announcements) rather than from news coverage. The Google and BIP-361 events are 14 days apart and their windows overlap, so they are estimated jointly in one regression rather than pooled. The first draft of BIP-360 (27 September 2024; then called P2QRH and including post-quantum signature schemes, redesigned from 2025 on as an output type with no public-key spending path that itself introduces no post-quantum signatures, and renamed P2MR in February 2026 (*16*)) is used only as a secondary event: the two weeks that followed coincided with a wave of media coverage of quantum computers “breaking encryption,” and the date on which it received its number (18 December 2024) falls inside the Willow estimation window, so it cannot be identified on its own. The first draft of the proposal by Lopp and coauthors was posted to the bitcoindev mailing list on 12 July 2025 (*53*) and submitted to the improvement-proposal repository as pull request (PR) #1895 on 15 July. We use the submission date as the event date because it is the date on which the proposal entered the official repository and major media coverage began on that day; the two dates are three days apart, and we did not re-estimate with 12 July as the event date. In the versions public on the dates of the Lopp proposal and the BIP-361 merge, the second phase invalidated legacy-signature spends and froze unmigrated coins, with a recovery mechanism left open as a third phase; a later revision (bitcoin/bips PR #2146) merged the second and third phases into a requirement that legacy-signature spends carry a rescue proof. The main text describes BIP-361 as currently written. Both versions propose restricting spends of unmigrated coins, so the classification by channel in the main text is unaffected.

The attention index combines daily page views of four Wikipedia articles (“Shor’s algorithm,” “Post-quantum cryptography,” “Quantum computing,” and “Quantum supremacy”) (*54*) with the share of cryptocurrency stories in GDELT that mention quantum (per thousand stories) (*23*). Each component is log-transformed, the median of the same weekday over the previous four weeks is subtracted, and the first principal component (PC1) is extracted. PC1 explains 51% of the variance; the four Wikipedia components load at 0.48 to 0.52 and the GDELT component at 0.11, so general quantum attention mainly reflects Wikipedia page views. Bitcoin-quantum attention combines GDELT stories that mention both quantum and Bitcoin (relative to the number of cryptocurrency stories) with Google Trends for “bitcoin quantum” (*55*); the Trends series is treated as missing when more than 20% of the previous 28 days are zero. The Wikipedia and Trends data were frozen after the first download (24 September 2026) to ensure reproducibility. Attention to an event is reported as an empirical $P$ value: the share of all 8-day windows in the same year that contain no event or identified spike and whose peak is at least as high as the event’s peak. The event peak is the maximum over the 8 days starting on the event day ($[0, +7]$); the peaks marked in Fig. 1B use the $[-2, +7]$ window, and the two differ only for Gidney and BIP-360, the two events without a clear peak. Attention spikes are detected by a mechanical rule: general quantum attention of at least 3 standard deviations, at least 7 days from any event. All 11 detected spikes are excluded from the placebo pool regardless of their source. Manual checking is used only to label the sources of the spikes (such as the release of Microsoft’s Majorana 1 and World Quantum Day); the main placebo pool is identical whether the exclusion window starts on the manually verified source date or on the detected spike date.

Placebo dates are all Tuesdays from June 2024 to 60 days before the freeze date such that the interval $[s - 30, s + 14]$ contains no event or identified attention spike (so that the placebo date’s own estimation window contains no real shock), the maximum of general quantum attention within 3 days of $s$ is below 2 standard deviations, and 30 days of data remain after the end of the 30-day window to determine y1 strict. The main placebo pool has 29 dates; as a robustness check we use a stricter symmetric exclusion of ±30 days (15 dates). Three non-quantum news days serve as negative controls, chosen by a mechanical rule: general Bitcoin attention (the mean of the anomalies in page views of the Wikipedia article “Bitcoin” and in the number of GDELT Bitcoin stories) of at least 1.5 standard deviations, general quantum attention below 0.5 standard deviations on each of the 3 days before and after, a weekday, and the same event and spike exclusions as for placebo dates; days are taken in descending order of Bitcoin attention and at least 30 days apart. The three days selected are 6 November 2024 (vote counting in the US presidential election, with Bitcoin at an all-time high) (*56*), 14 August 2025 (Bitcoin rising above US$124,000 to an all-time high) (*57*), and 21 November 2025 (Bitcoin falling intraday to about US$82,000 amid large liquidations across crypto markets) (*58*). The last coincides with Coinbase’s on-chain migration and is flagged separately in table S2. The two positive controls (FTX and Randstorm) predate this pool, so we apply exactly the same rule to the period from February 2022 to May 2024 to obtain a contemporaneous pool of 59 Tuesdays (with spike windows starting on the detected spike date). Starting the windows at the manually verified source dates (50 dates) and a symmetric ±30-day exclusion (42 dates) serve as robustness checks. Applied from June 2024 on, the same rule reproduces the main placebo pool date for date.

### *6. Matching, estimation, and randomization inference*

Within each event we match groups L and C by coarsened exact matching (*27*) on balance (4 bins), coin age (4 bins), script family (3 classes), time of first appearance (≤2010, 2011–2015, 2016–2019, 2020–2022, ≥2023), time since the last inflow (3 bins), and number of unspent outputs at $t - 1$ (1–2, 3–10, ≥11). Between 82 and 88% of L keys are on the common support. The comparison between groups T and C drops the script-family dimension.

Let $\theta_d(k)$ denote the difference between the two groups’ cumulative outcomes $k$ days after date $d$ (an event date or a placebo date), with the control group reweighted to the treatment group’s distribution across matching cells. The difference between L and C drifts slowly over time on placebo dates (about +0.2 percentage points in mid-2024, about −0.3 percentage points from October 2024 to January 2025, and about +0.2 percentage points from November 2025 on). Rather than comparing with the mean of the whole pool, we therefore run a local linear kernel regression of the placebo $\theta$ on calendar time (Gaussian kernel, bandwidth $h = 90$ days; 60 and 120 days as robustness checks) to obtain the counterfactual baseline at the event date, $\hat{f}(t_{\mathrm{e}})$, and define the event effect as $\beta_{\mathrm{e}}(k) = \theta_{\mathrm{e}}(k) - \hat{f}(t_{\mathrm{e}})$. This amounts to a stacked difference-in-differences with placebo dates close in time as the comparison periods (*28*). The positive controls, FTX and Randstorm, use the contemporaneous placebo pool described above, with the same method.

Inference is by randomization (*29*). For each placebo date a leave-one-out residual $\theta_s - \hat{f}_{-s}(t_s)$ is computed; together these residuals form the distribution of $\beta$ in the absence of an event. The two-sided $P$ value for a single event is $(1 + \#\{|\text{residual}| \geq |\beta_{\mathrm{e}}|\}) / (1 + \text{pool size})$, with a minimum of 1/30 for 29 placebo dates and 1/60 for 59 contemporaneous placebo dates. The 90% interval is $[\beta - q_{0.95}, \beta - q_{0.05}]$, where $q$ denotes quantiles of the residual distribution. The pooled estimate for the six events is the arithmetic mean, with a null distribution obtained by drawing 6 dates from the placebo pool without replacement, 1,000 times (random seed 20260923). The joint estimate for Google and BIP-361 stacks the daily effect paths of the two events, allows separate constant effects for days 0–7 and 8–30 for each, identifies them from the calendar days that belong to only one of the two events, and takes its null distribution from all pairings of placebo residual paths (812 pairs). Hazard ratios for first migration are estimated with a piecewise exponential (Poisson) model stratified by matching cell, again net of the baseline and with randomization inference. Sampling standard errors based on within-cell sums of squares serve only as a secondary reference, because they do not account for drift over time.

### *7. Equivalence tests*

We assess the null against two substantively meaningful equivalence bounds (*30*). $\delta_1$ is the counterfactual 30-day migration rate of group L (the average observed level over the six events, 1.41%, minus the estimated effect, giving 1.40 percentage points; keys equally weighted, y1 strict), that is, a warning that doubles migration. $\delta_2$ is one quarter of the positive-control effect (Randstorm public disclosure, contemporaneous baseline; supplementary text S6), or 0.43 percentage points. When the 90% interval of the pooled estimate lies entirely within $[-\delta, +\delta]$, we reject at the 5% level the null hypothesis that the effect is at least $\delta$ (two one-sided tests). The 90% interval of the main result is $[-0.048, +0.107]$ percentage points, which excludes both bounds.

### *8. Positive control: Randstorm*

Randstorm was publicly disclosed on 14 November 2023 (*33*). BitcoinJS 0.1.3 and wallets built on it generated private keys through the JSBN library, whose random-number pool was filled by Math.random(), which is not cryptographically secure in some browsers, so the resulting private keys could be guessed (*33*, *59*). Unciphered stated that the affected wallets it had observed were generated in 2011–2015 and that from 10 October 2023 it had been notifying potentially affected users by email and text message (*32*). On 20 March 2014 BitcoinJS replaced the JSBN random numbers with the cryptographic random-number interfaces of browsers and Node.js (*59*). The public-key format provides a proxy for identifying potentially affected wallets. BitcoinJS 0.1.3 used uncompressed public keys by default when generating new keys (ECKey.compressByDefault = false) and switched to compressed keys by default only after a refactoring on 17 April 2014 (*59*); the June 2013 source code of the Blockchain.info web wallet generated new addresses through this path (*60*); and Bitcoin Core has used compressed public keys by default for new wallets since version 0.6.0 (30 March 2012) (*61*). Because almost all new keys used uncompressed public keys before March 2012, leaving no control group, we restrict the treatment cohort to L-group hash160 keys first seen between April 2012 and March 2014 (after Bitcoin Core switched to compressed keys and before BitcoinJS fixed its random numbers), with uncompressed keys (38,785) as the treatment group and compressed keys (44,716) as the control group. The key format is read from the unlocking scripts of spent inputs and is available for more than 99% of the cohort’s keys; keys seen in both formats (89) are removed. The main estimate is defined in the same way as the placebo estimates and uses only keys with inflows in the 12 months before $t - 1$ (1,533 uncompressed and 1,349 compressed). Most keys in this cohort have long been inactive; including them lowers the effect to +0.259 percentage points ($P = 0.033$; table S2), so the response is concentrated among keys with recent activity. All other settings follow the main analysis. We also estimate the 30-day effect with 10 October 2023, the day Unciphered published a brief notice and began notifying users, as the event date, using the same snapshot rule and the contemporaneous placebo pool; its window (10

October to 9 November) does not overlap that of the public disclosure. The 14 November estimate is therefore the additional response of the cohort that remained after the earlier notifications (supplementary text S6).

Identification checks: by month of first appearance, the share of uncompressed public keys is 100% before March 2012, falls to 40 to 60% after the release of Bitcoin Core 0.6, rises back to about 60% in the second half of 2014, and drops to 10 to 20% after March 2015, in line with the dates recorded in primary sources (Fig. 2C). An uncompressed key marks the vintage of a wallet; it does not mean that the wallet was affected. According to its GitHub issue record, Electrum, which used its own random-number implementation, still generated addresses with uncompressed public keys in the same period (*62*), and the main generator of bitaddress.org switched to compressed addresses by default only in February 2016 (*63*). The treatment group therefore includes unaffected keys, and any compressed keys generated by the affected library would fall into the control group. Both bias the estimate toward zero: it is an intention-to-treat effect and understates the response of those truly affected.

### *9. Behavioral segments of exposed coins*

Starting from the L-group snapshot on the day before the Willow announcement (8 December 2024; 6,197,925 BTC), we follow each key to the freeze date and assign it to mutually exclusive classes in the following order, with amounts measured at the starting balance: exchange or custodian (rules of section 3); A, confirmed migrated (starting coins spent, balance below 0.01 BTC on the freeze date, and at least half of outflows y1 strict); B, moved but still exposed (starting coins spent and balance below 0.01 BTC on the freeze date, but less than half of outflows to strictly protected addresses); C, confirmed active but not migrated (balance of at least 0.01 BTC on the freeze date and a spend within the past 3 years); E, behaviorally unreachable (last spend, or last large receipt, meaning a single receipt of at least 1% of the starting balance, more than 10 years ago); D, indeterminate (the rest); and small keys (starting balance below 0.01 BTC, the same threshold as for the risk set of the behavioral analysis; this is a sample definition, not dust; see section 10). Dormancy is judged from the last large receipt rather than the last receipt so that dust-like small transfers sent by others do not reset a key’s dormancy. The Patoshi block list is a public compilation of 21,953 blocks possibly mined by Satoshi Nakamoto (*36*, *64*). The sensitivity analysis sets the activity window to 1, 3, or 5 years and the dormancy threshold to 5, 10, or 15 years.

Stock bridge: the starting 6.198 million BTC, minus 2.654 million starting coins spent, plus 1.298 million coins later received by the starting keys, 0.182 million at keys that were in group C at the time of Willow and later became exposed, and 1.913 million at keys that were not in the Willow snapshot, equals the L-group stock of 6.939 million BTC on the freeze date, reconciled key by key. The freeze-date categories (active individuals, indeterminate, behaviorally unreachable, exchange or custodian, and small keys) follow the same rules and are computed for all 13.99 million keys in groups L and T.

### *10. Migration capacity and remaining exposure*

The number of days needed to complete migration is $T(\alpha) = \Sigma_j\, v_j / (\alpha \cdot B \cdot 144)$, where $B = 1{,}000{,}000$ virtual bytes (vB) is the block capacity (the virtual byte is Bitcoin’s unit of transaction size and block capacity), 144 is the number of blocks per day, and $v_j$ is the virtual size of migration transaction $j$. The upper bound assumes that each output is moved in its own transaction and the lower bound that all outputs of a key are combined in one. Input sizes take standard values calibrated on actual transactions in the 31 days before the freeze date: P2PK 114, P2PKH 148, P2SH 91.3, P2WPKH 68, P2WSH 104.5, and P2TR 57.5 vB (observed medians 112.5, 146.7, 91.3, 68.4, 104.5, and 57.6). Each migration transaction also has one 43-vB output (an output with a 32-byte witness program, the size of P2WSH, P2TR, and the P2MR proposed in BIP-360; migrating to P2WPKH gives 31 vB and lowers the upper bound for all exposed coins at 25% of block space from 362 to 329 days) and a fixed overhead of 10.5 vB (10 bytes for the version, lock time, and input and output counts, plus 0.5 vB for the SegWit marker). “Uneconomic outputs” are those worth less than their input size times the fee rate, that is, dust in the economic sense. Their number depends heavily on the fee rate: among exposed outputs, 66.96 million (67.5%, 327 BTC in total) are uneconomic at 10 satoshis per virtual byte (sat/vB), 11.44 million (11.5%, 49 BTC) at 5 sat/vB, and only 0.76 million (0.8%) at 1 sat/vB. At about US$860 at the freeze-date price, 0.01 BTC is far above the cost of spending at any fee rate, so we call keys with balances below 0.01 BTC “small keys” rather than dust. Given Q-day, the latest date to start migrating is $D(\alpha) = \text{Q-day} - T(\alpha)$. At $\alpha = 25\%$, exchanges and custodians would need 71 to 120 days to migrate their exposed coins, and moving the entire set of 165 million unspent outputs, including hash-protected coins, to post-quantum outputs would take 1.4 to 1.8 years (Fig. 4A).

Remaining exposure is simulated monthly for a closed cohort (the exposed coins on the freeze date, with no new exposure). The status quo scenario uses the y1-strict migration rates observed during the study period (Willow to the freeze date, 1.79 years): 4.46% a year for active individuals (175,000 / 2.217 million BTC / 1.79 years), 2.71% a year for exchanges and custodians (77,000 / 1.595 million / 1.79 years), and zero for indeterminate, unreachable, and small keys. This annualized rate is computed by coins for all confirmed-active individuals and is not on the same basis as the 30-day migration rate in section 7 (about 1.4%), which weights keys equally, covers only keys in the risk set, and includes routine payments; the two cannot be converted directly into each other. The “quarterly warnings” scenario adds 0.11 percentage points for active individuals every quarter (the upper end of the 90% interval for the effect of the quantum warnings). The “annual personal alerts” scenario adds 2.35 percentage points every year, comparable to the 30-day effect of the Randstorm notices (2.32 percentage points); using the effect of the public disclosure (1.73 percentage points) instead raises the share remaining after 10 years from 74% to about 76%. The upper-bound scenario assumes that all exposed coins of active individuals, indeterminate keys, and exchanges migrate linearly within three years. Behavioral effects are estimated as shares of keys but applied as shares of coins in the scenarios, so they indicate orders of magnitude only. Under the status quo, 80% of the exposed coins on the freeze date (5.71 million BTC) remain exposed after 10 years and 72% after 15 years; with quarterly warnings, 79% remain after 10 years (Fig. 4B).

### *11. Ethics statement*

This study uses only public Bitcoin ledger data. It neither identifies nor attempts to infer the identity of any person behind an address or key; labels for exchanges, custodians, and early miners are used only for aggregate statistics. The study involves no human subjects.

## Supplementary Text

### *S1. Comparison with existing estimates of exposure*

An earlier Deloitte estimate put the figure at just over 4 million BTC (about 25%), counting only P2PK outputs (about 2 million) and reused P2PKH addresses (about 2.5 million) (*65*). Chaincode Labs estimated in May 2025 that about 6.26 million BTC (about 30%) faced long-term exposure, including about 1.72 million in P2PK and about 147,000 in Taproot outputs (*14*). Glassnode estimated 6.04 million BTC (30.2%) in May 2026 (*22*). Google’s quantum team estimated about 6.9 million BTC in March 2026, of which slightly more than 1.7 million were in P2PK outputs (*19*). BIP-361 states that more than 34% of bitcoin had revealed public keys as of 1 March 2026 (*20*). Google’s team also estimates that dormant quantum-vulnerable coins may total as many as 2.3 million (*19*), close to our 1.77 million to 2.27 million behaviorally unreachable coins across dormancy thresholds (materials and methods, section 9). Our freeze-date figure is 7.16 million BTC (35.6%), with 1.71 million in P2PK and 218,000 in Taproot outputs. The differences from the estimates above come mainly from three sources: we count all Taproot outputs as exposed; we count nested SegWit addresses as exposed from their first spend; and the exposed stock continued to grow between May and September 2026. The Deloitte estimate predates the activation of Taproot (November 2021) and does not include script types other than P2PK and P2PKH.

## *S2. Composition of y1 strict and stricter definitions*

y1 strict requires coins to be moved to a hash address never before seen on chain and to stay there for 30 days. It can still include payments to recipients who use new addresses, change that a wallet places in a new address by default, the one-time deposit addresses that exchanges generate for each user, and CoinJoin (a privacy technique in which several people combine their coins in one transaction to obscure where the funds go). We follow each y1-strict output’s transaction, and where the output went next, for one hop. Transactions fall into three patterns: sweeps to new addresses (all outputs other than change are y1 strict), payments or change (the same transaction has other recipients), and CoinJoin (at least 3 input keys and at least 3 outputs of equal value). Destinations fall into four classes: unspent at the freeze date; spent in a transaction paying an exchange address; consolidated (spent in a transaction with at least 20 inputs, the typical way in which exchanges consolidate deposit addresses); and other spends. In a random sample of 200 y1-strict transactions from the main event windows, drawn with a fixed seed and classified automatically by these on-chain rules, 70% were payments or change, 21% were sweeps to new addresses that did not later reach an exchange, 9% later reached an exchange or were consolidated, and 1% were CoinJoin. Thus, only part of y1 strict is migration initiated by holders.

There is no reason for this kind of misclassification to differ between the exposed and control groups, so it mainly adds noise. We re-estimate with four progressively stricter definitions (table S2): (i) sweeps to new addresses only; (ii) sweeps to new addresses that did not later reach an exchange or get consolidated; (iii) outputs still unspent at the freeze date; and (iv) transactions with no output to an exposed address or an exchange (which also counts holders who spread their coins over several new addresses when switching wallets). The pooled effect of the quantum warnings is small under every definition: +0.060 percentage points for sweeps to new addresses (90% interval +0.010 to +0.141, $P = 0.14$) and +0.021 to +0.056 percentage points under the others, all within both equivalence bounds. Under the sweep definition the lower end of the interval is slightly above zero while the randomization $P$ value is not significant. The reason is that the placebo distribution is not centered on zero (mean −0.009 percentage points): the interval uses equal-tailed quantiles of the placebo distribution, whereas the $P$ value compares absolute values, so the two can disagree. With a 60-day bandwidth or the symmetric placebo pool, the interval includes zero. Even at the upper end of its interval, this effect is only 16% of the baseline rate under this definition (0.90%).

The composition of transactions shows that the Randstorm response consisted almost entirely of whole-balance migration. In the 30 days after the disclosure, treatment-group keys with recent activity initiated 64 y1-strict transactions, 62 of them sweeps to new addresses; by amount, only 1.5% of these coins later reached an exchange or were consolidated. Of 10 sweeps spot-checked, 8 went to new native SegWit (P2WPKH) addresses. This is migration of the kind made when switching wallets, not selling.

These classifications rest entirely on on-chain rules; the sample list and the code are publicly available together with the data (*51*, *52*).

### *S3. Attention and confounding events*

The jump in the general quantum-attention index on the day BIP-361 was merged (14 April 2026) came almost entirely from a single Wikipedia article, “Quantum computing” (34,907 views that day, against about 2,400 normally), and the Bitcoin-specific index did not rise. Broken down by platform and type of visitor, all of the increase came from human users. The day was World Quantum Day, and the same article also saw a rise on that date in 2025. The attention peak on that day therefore cannot be attributed to BIP-361. Attention to Willow peaked the day after the announcement (10 December 2024), and a separate round of Bitcoin-specific media discussion followed on 17 December 2024.

### *S4. Coin-weighted results*

With coin weighting, the pooled effect of the six events is −0.38 percentage points (90% interval −0.82 to +0.18; $P = 0.21$); after removing all keys with large transfers it is −0.65 percentage points ($P = 0.001$), coming mainly from the period around Willow. The coin-weighted effect of Willow alone is −2.1 percentage points ($P = 0.03$). These negative values reflect fund movements by a few large holders around the events, not an increase in protective migration; no specification shows a positive response. In the balance strata, the negative effect for the 10–100 BTC stratum (−0.22 percentage points, $P = 0.001$) likewise comes mainly from the three earliest events (Willow −0.85, Gidney −0.34, and Lopp −0.43 percentage points). The quantum-event part of table S2 contains more than twenty specifications, so one or two would be expected to reach significance at the 10% level by chance; both significant results point away from protection and do not support the claim that warnings induced protection.

### *S5. Break-even for migration*

Moving a single exposed output to a new hash address takes a transaction of about “input + 43 + 10.5” vB (section 10): about 202 vB with a P2PKH input and about 122 vB with a P2WPKH input. At a fee rate of $f$ (sat/vB) the cost is $c = v \cdot f$. If a holder with balance $b$ believes that the probability of the coins being stolen before the holder would have migrated anyway is $p$, the expected benefit of migrating is $p \cdot b$, and migrating pays if and only if $p > c/b$. With a P2PKH input and $f = 10$, $c \approx 2{,}000$ satoshis, so the threshold is 0.20% for $b = 0.01$ BTC, 0.002% for $b = 1$ BTC, and 0.00002% for $b = 100$ BTC; at $f = 100$ each is multiplied by 10. For reference, a 2024 expert survey put the probability that a quantum computer able to break RSA-2048 within 24 hours appears within 5 years at 5 to 14%, and within 10 years at 19 to 34% (*34*). The calculation leaves out the time cost and operational risk of migrating, as well as the savings from combining one holder’s outputs in a single transaction; the two work in opposite directions, and both are far smaller than the gap between these thresholds and the expert probabilities.

### *S6. Contemporaneous baseline for the positive control and the notices of 10 October*

The difference in migration rates between keys with uncompressed and compressed public keys (U − C) also drifts with calendar time on dates without events: the 30-day difference on contemporaneous placebo dates in 2022–2024 ranges from −0.43 to +2.01 percentage points, whereas the mean for the 2024–2026 main placebo pool is only +0.01 percentage points (fig. S6A). The counterfactuals for both positive controls therefore come from the contemporaneous placebo pool (section 6), with the same method as for the quantum events: a local linear kernel regression of $\theta$ on the 59 contemporaneous placebo dates ($h = 90$ days) and randomization inference based on leave-one-out residuals. The 30-day effect of the public disclosure on 14 November is +1.73 percentage points (90% interval +0.78 to +2.33; $P = 0.017$, the smallest value attainable with 59 placebo dates; 3.4 standard deviations above the placebo residuals). The treatment group’s observed level is 2.70% and its counterfactual level 0.97%, a ratio of 2.8. With the mean of the 2024–2026 main placebo pool as the baseline, the effect is +2.35 percentage points and the ratio 7.7. The raw difference on the event date is the same under both approaches (+2.36 percentage points); the whole gap comes from the baseline, since the local linear baseline from the contemporaneous pool is +0.63 percentage points on the disclosure date. This baseline is driven in part by a few placebo dates in February and March 2024 (differences of +1.06 to +2.01 percentage points), which may still contain migration continuing after the disclosure (fig. S6B). If so, the baseline is biased upward and 1.73 percentage points is a conservative estimate. Starting the spike-exclusion windows at the manually verified source dates (50 dates), using a symmetric ±30-day exclusion (42 dates), or merging the contemporaneous and main placebo pools (88 dates) gives effects of +1.63 to +1.78 percentage points, each with the smallest $P$ value attainable in its pool (table S2). The collapse of FTX has an effect of −0.67 percentage points ($P = 0.15$), with no positive response.

On 10 October 2023 Unciphered published a brief notice stating that it had found a serious vulnerability in a Bitcoin wallet library (without naming the library) and had begun notifying potentially affected users; users who received a notice were contacted by email or text message (*32*). This was 35 days before the public disclosure. With 10 October as the event date (snapshot on 9 October) and the same rules and placebo pool, the 30-day effect is +2.32 percentage points (+1.38 to +2.92; $P = 0.017$; 4.6 standard deviations above the placebo residuals), with an observed level of 3.33% and a counterfactual level of 1.00%, a ratio of 3.3; the 7-day effect is +0.20 percentage points ($P = 0.40$). The cumulative difference before subtracting the baseline stays at or below 0.3 percentage points for the first 12 days after the notices began, rises to 1.3 percentage points within a single day on day 13 (23 October), and keeps rising thereafter, reaching 3.3 percentage points on the day before the public disclosure and 5.5 percentage points 30 days after it (fig. S6B). Unciphered’s notice says only that notifications had begun (*32*), and we cannot observe the daily batches in which they were sent, so we cannot tell whether the lag of about two weeks reflects staggered delivery, the time holders needed to carry out the migration, or other contemporaneous factors. The notice window (10 October to 9 November) and the disclosure window (14 November to 14 December) do not overlap. The latter starts from the 13 November snapshot, so keys that had already moved their balances below the threshold during the notice period are no longer counted. The two estimates are therefore successive parts of the response to one chain of events, not two counts of the same response. The design cannot separate the effects of the individual notices and the public disclosure. The main text uses the public disclosure as the main positive-control estimate and sets $\delta_2$ from it for two reasons: like the quantum events, it was information addressed to the public, and its effect is the smaller of the two, so the equivalence bound based on it is stricter.

### *S7. High-attention and low-attention events*

By the attention tests in table S1, only the Willow announcement and Google’s estimate for the elliptic-curve discrete logarithm problem (ECDLP) raised general quantum attention significantly ($P < 0.005$), and the Google estimate also raised Bitcoin-quantum attention significantly ($P = 0.005$); the peak in general attention on the day BIP-361 was merged came from World Quantum Day on the same date (supplementary text S3). We call the first two the high-attention events and estimate pooled effects for subsets with the same method as in the main analysis: a subset’s effect is the arithmetic mean over its events, and its null distribution is obtained by drawing the same number of dates from the 29 placebo dates without replacement, 1,000 times (random seed 20261001). The 30-day effect of the two high-attention events pooled is −0.059 percentage points (90% interval −0.176 to +0.161; $P = 0.45$), and that of the other four is +0.042 percentage points (−0.031 to +0.177; $P = 0.48$); dropping BIP-361, which coincided with World Quantum Day, the remaining five events give −0.004 percentage points (−0.071 to +0.113; $P = 0.95$) (table S2). Individually, Willow gives −0.217 percentage points ($P = 0.10$) and the Google estimate +0.098 percentage points ($P = 0.40$). The 90% intervals of all subsets lie within $\pm\delta_2$ (0.43 percentage points). Figure S3 shows the same result in calendar time: neither high-attention event lies above the band of placebo residuals, and the Willow difference lies slightly below the lower edge of the band.

### *S8. Composition of the exposed set by outputs and new exposure*

Counting outputs rather than coins gives a very different picture of the exposed set (Fig. 3B). Fifty-four percent of exposed outputs belong to small keys with balances below 0.01 BTC (12.44 million keys, 89% of exposed keys), which together hold only about 7,000 BTC; six in ten of these outputs are Taproot outputs, mostly outputs of a few hundred satoshis left by inscription-type transactions. Of the coins held by behaviorally unreachable keys on the freeze date, 1.71 million BTC are in P2PK outputs.

New exposure kept appearing during the study period. Of the legacy exposed stock on the freeze date, 1.91 million BTC came from keys that held no balance at the time of Willow, and another 180,000 BTC from keys that were then still hash-protected and revealed their public keys later (fig. S1 and section 9).

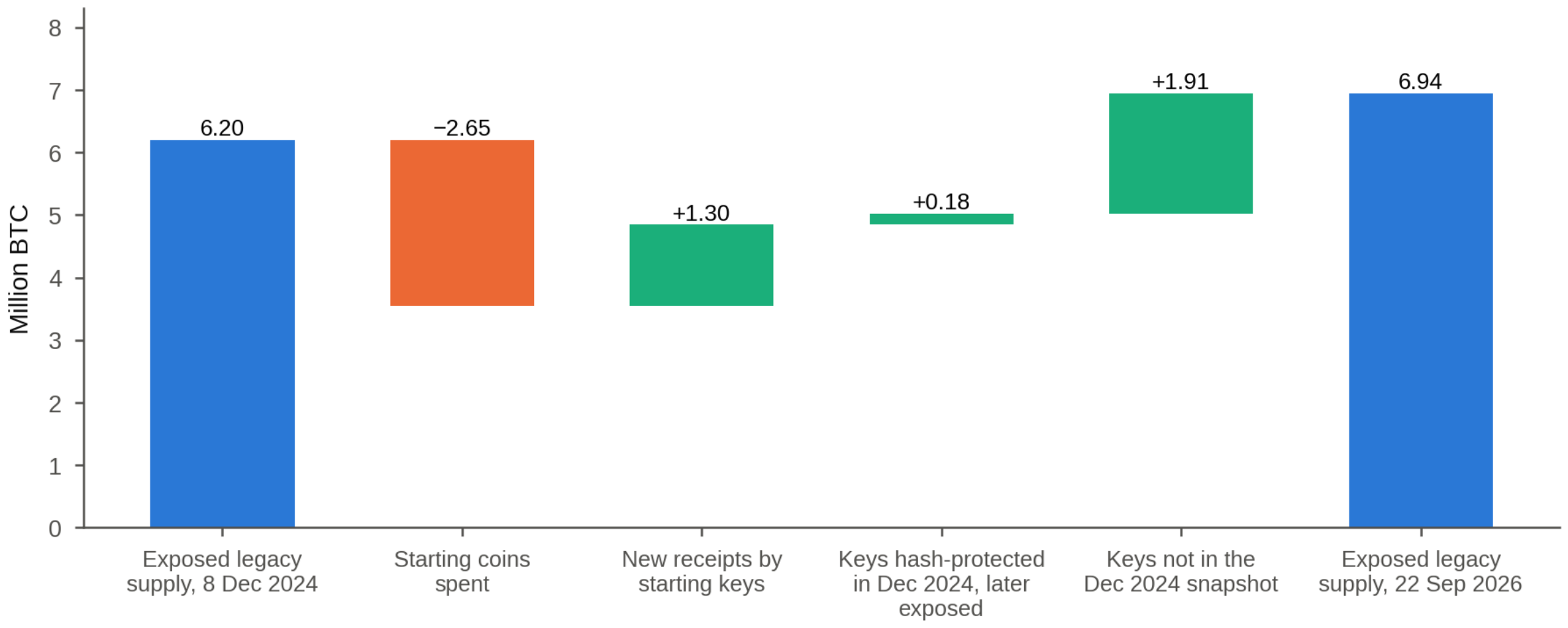

Fig. S1. Bridge of the legacy exposed stock from 8 December 2024 to 22 September 2026. Millions of BTC, reconciled key by key.

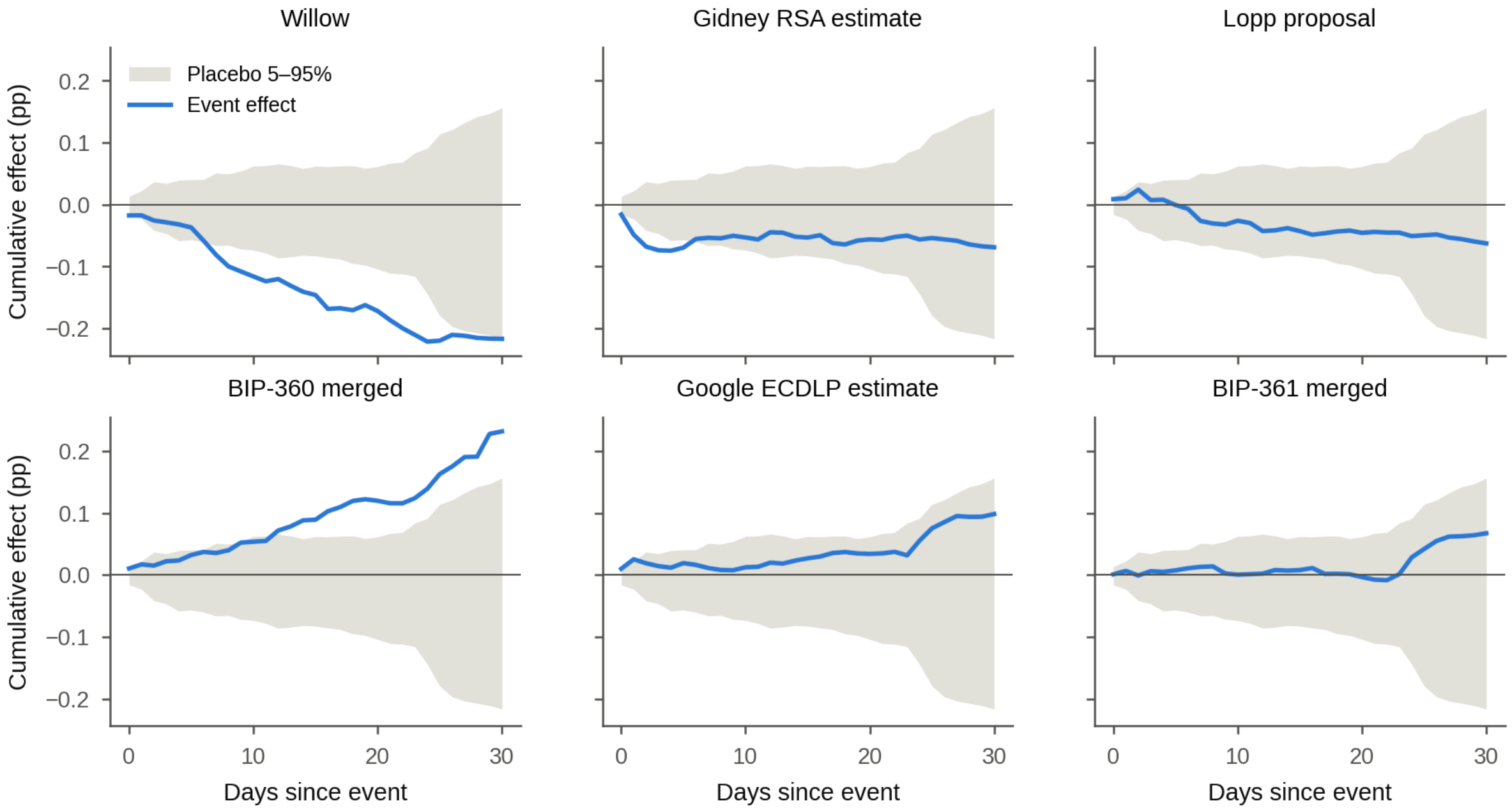

Fig. S2. Cumulative effect paths over days 0 to 30 after the six quantum-risk events.

Exposed group versus matched controls, y1-strict definition, keys equally weighted, net of the local linear baseline. The gray band spans the 5th to 95th percentiles of the leave-one-out residuals on the 29 placebo dates. The cumulative effect is the difference between the two groups’ cumulative migration rates minus the baseline and can move up or down from day to day. pp, percentage points.

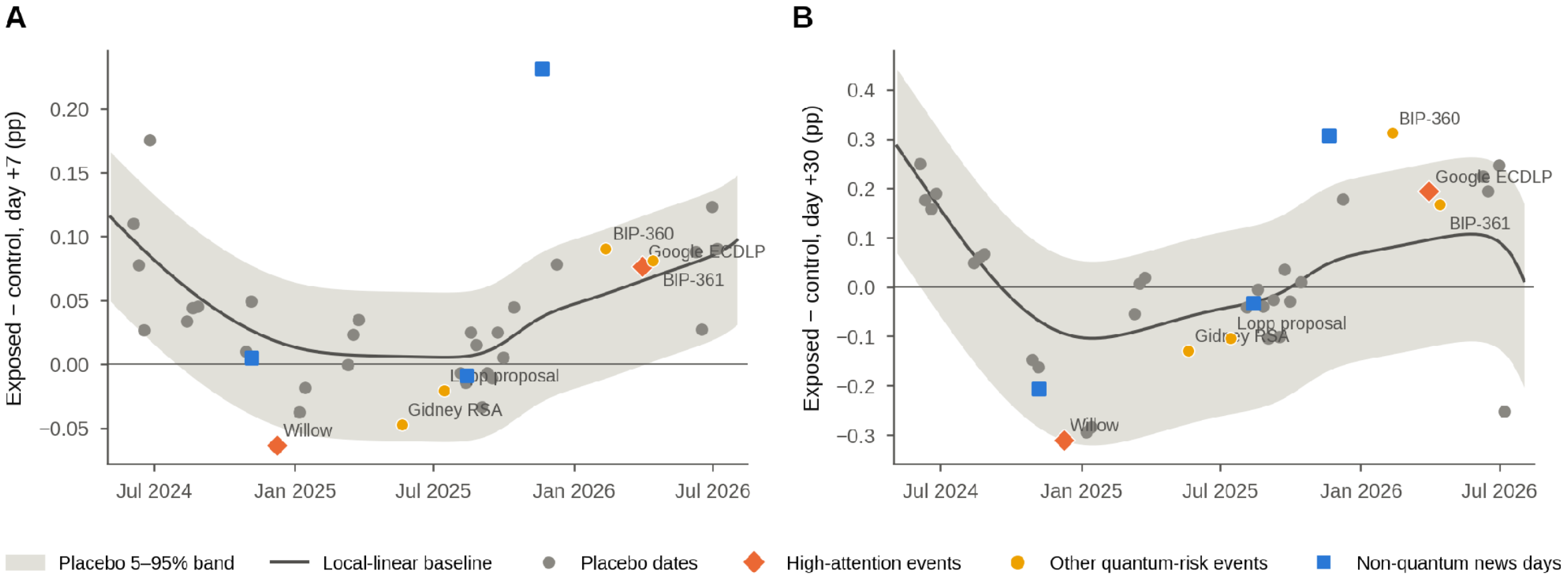

Fig. S3. Placebo diagnostics in calendar time.

Raw difference between the exposed group and matched controls (y1 strict, keys equally weighted) at (**A**) +7 days and (**B**) +30 days. Gray points are the 29 placebo dates, the curve is their local linear fit ($h = 90$ days), and the gray band is the fit plus the 5th to 95th percentiles of the leave-one-out residuals. Diamonds mark the two high-attention events, circles the other four quantum-risk events, and squares the non-quantum news days. An event’s effect is the vertical distance from its point to the curve.

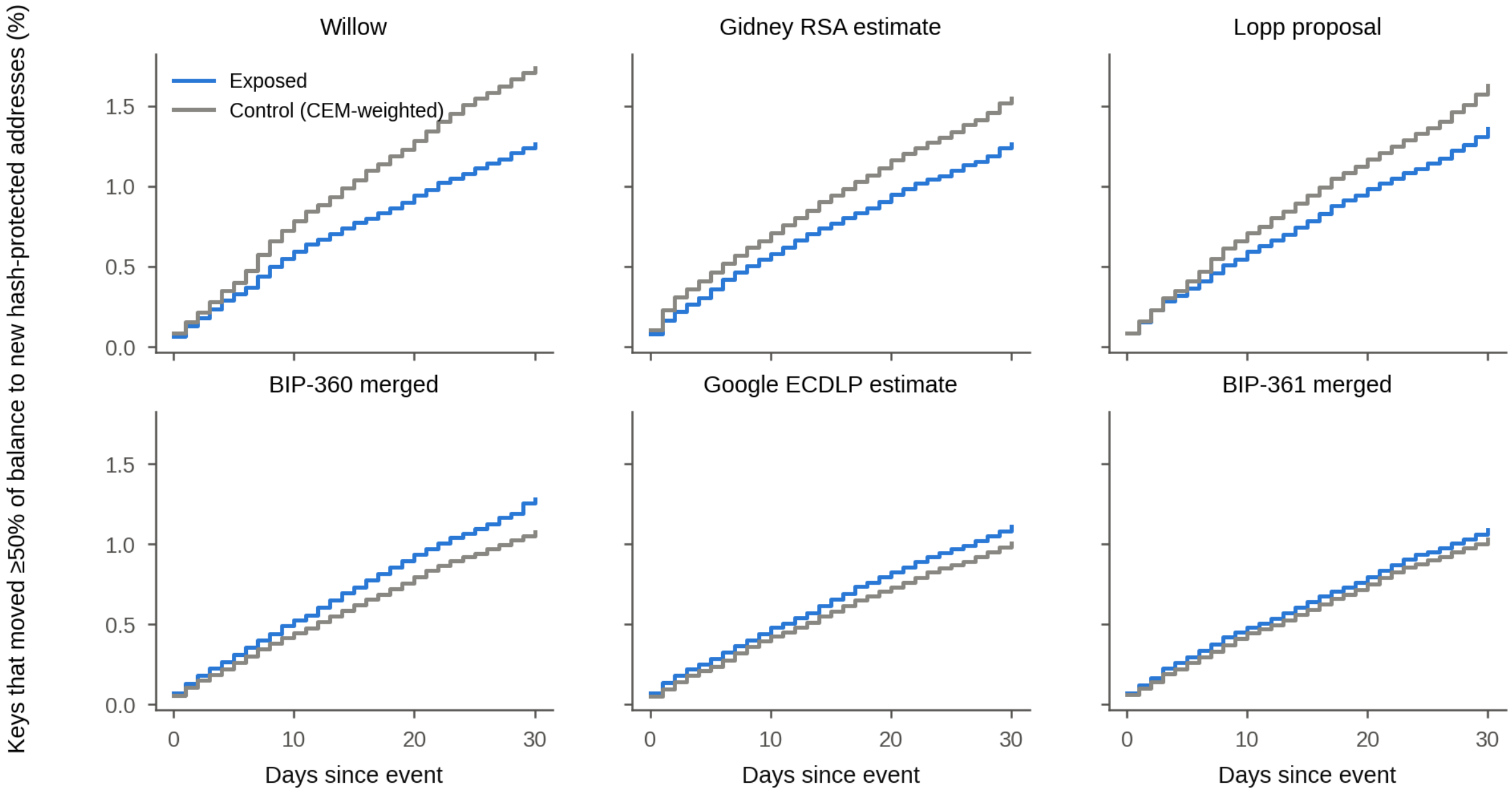

Fig. S4. Cumulative share of keys making a first protective migration.

A first protective migration occurs when cumulative y1-strict outflows reach half of the pre-event balance. Exposed group and control group reweighted by matching cell. The curves show raw levels, before the baseline that drifts with calendar time is subtracted (see fig. S3).

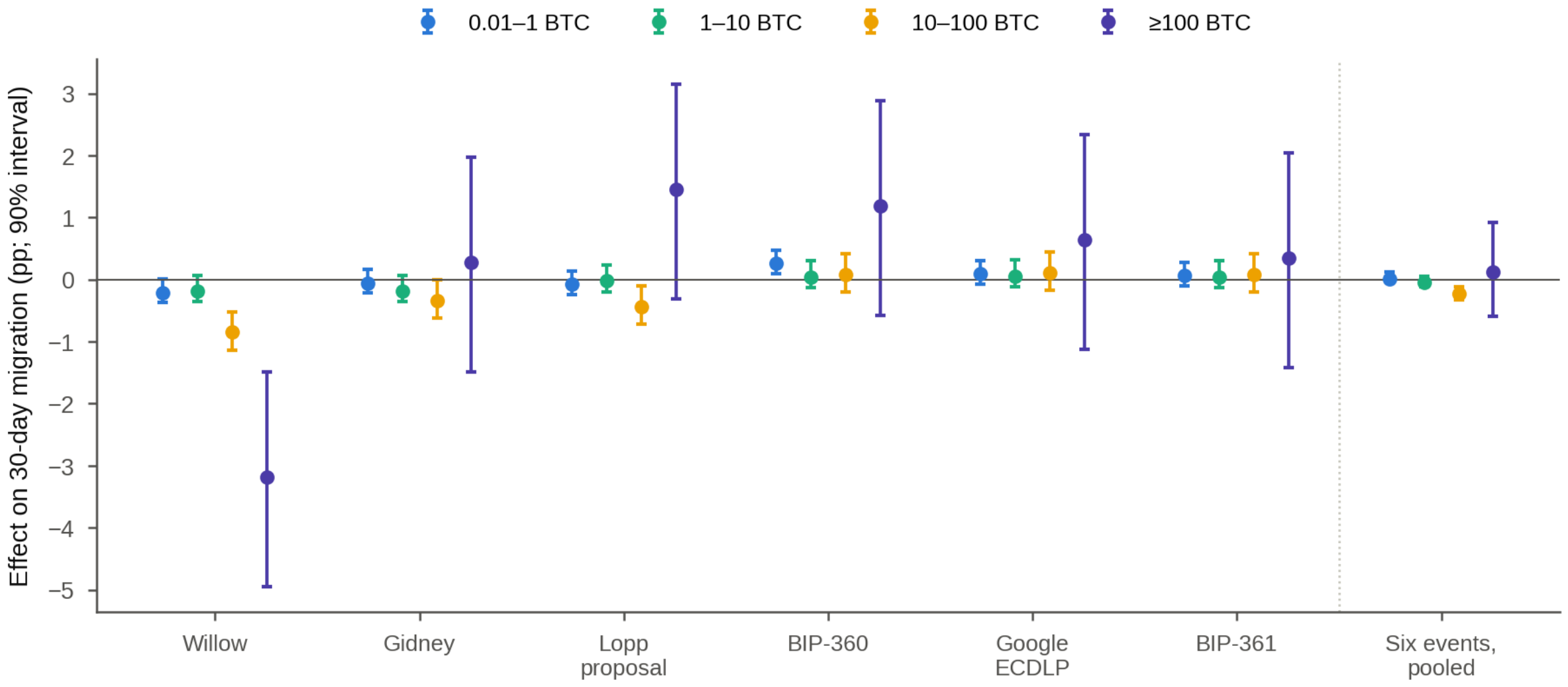

Fig. S5. Thirty-day effects by pre-event balance.

y1 strict, keys equally weighted, 90% randomization intervals. The rightmost group is the pooled estimate for the six events.

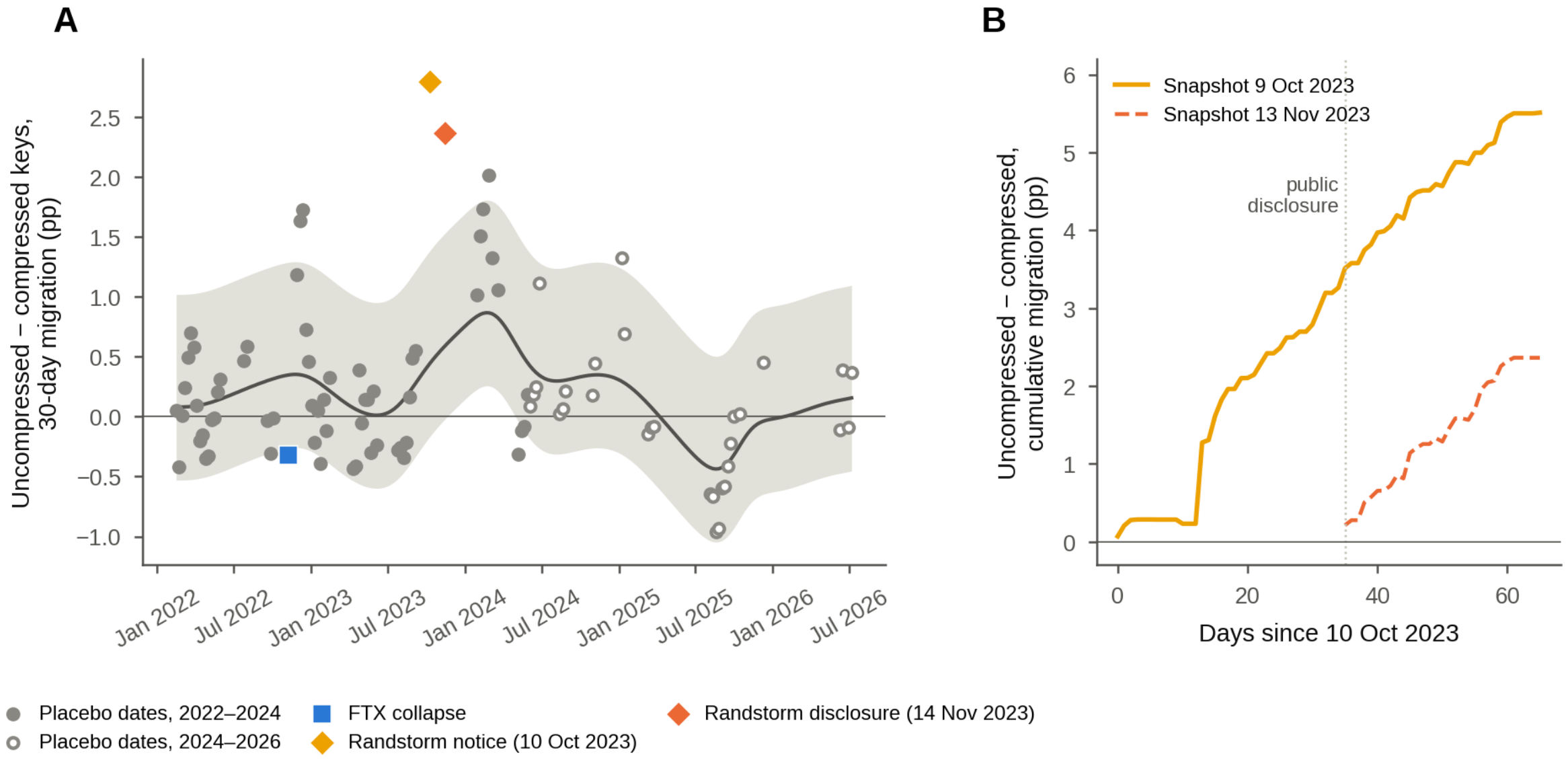

Fig. S6. Contemporaneous baseline for the Randstorm positive control.

(**A**) Difference in 30-day migration rates between keys with uncompressed and compressed public keys (keys with recent inflows, main window, before subtracting the baseline). Solid gray points are the 59 contemporaneous placebo dates in 2022–2024 and open points the 29 main placebo dates in 2024–2026; the square marks the FTX collapse, and the yellow and orange diamonds mark the Randstorm notices (10 October 2023) and the public disclosure (14 November 2023). The curve is the local linear fit to all 88 placebo dates ($h$ = 90 days), and the gray band is the fit plus the 5th to 95th percentiles of the leave-one-out residuals; the estimates in the main text use only the contemporaneous placebo dates. (**B**) Daily cumulative difference in migration between uncompressed and compressed keys, starting from the snapshot of 9 October 2023 (solid line, before subtracting the baseline); the vertical line marks the public disclosure on 14 November. The dashed line is the same difference starting from the snapshot of 13 November, shifted onto the same time axis.

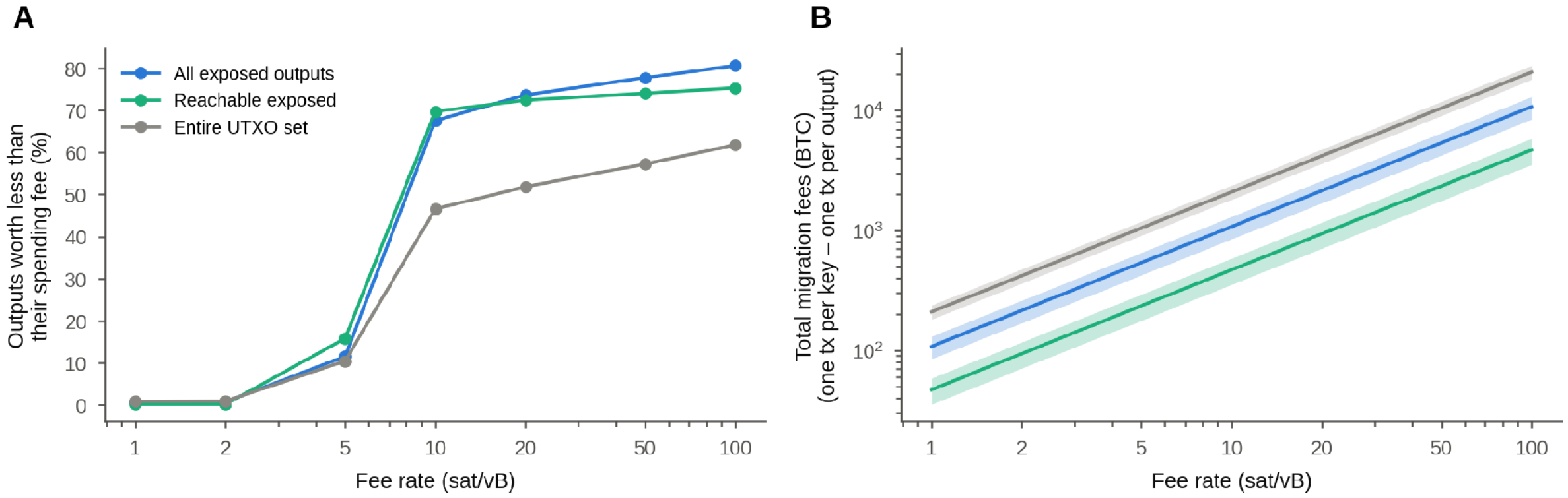

Fig. S7. Uneconomic outputs and total migration fees by fee rate.

(**A**) Share of outputs worth less than their own spending cost (input size times fee rate), by fee rate. (**B**) Total fees needed to migrate all outputs; the lower edge of the shading assumes that a key’s outputs are combined in one transaction and the upper edge that each output is moved in its own transaction. sat/vB, satoshis per virtual byte; tx, transaction.

Table S1. Event list.

| Event | Date | Category | Primary source | *P* (general) | *P* (Bitcoin) |
| --- | --- | --- | --- | --- | --- |
| **Main events** | | | | | |
| Willow announcement | 2024-12-09 | Hardware | Google Quantum AI announcement; *Nature* paper (*17*) | <0.005 | 0.14 |
| Gidney RSA resource estimate | 2025-05-21 | Science | arXiv:2505.15917 v1 (*18*) | 0.69 | 0.22 |
| Lopp migration proposal released | 2025-07-15 | Governance | bitcoin/bips PR #1895 (later numbered BIP-361) | 0.19 | 0.36 |
| BIP-360 merged | 2026-02-11 | Governance | Merge of bitcoin/bips PR #1670 (*16*) | 0.77 | 0.75 |
| Google ECDLP estimate | 2026-03-31 | Science | arXiv:2603.28846; Google Research blog (*19*) | <0.005 | 0.005 |
| BIP-361 merged | 2026-04-14 | Governance | Merge of bitcoin/bips PR #1895 (*20*) | <0.005* | 0.72 |
| **Positive controls** | | | | | |
| Randstorm notices | 2023-10-10 | Wallet vulnerability | Unciphered notice (*32*) | — | — |
| Randstorm disclosure | 2023-11-14 | Wallet vulnerability | Unciphered disclosure report (*33*) | 0.89 | 0.69 |
| FTX collapse | 2022-11-08 | Exchange | FTX halts withdrawals; bankruptcy filing on 11 November | 0.14 | 0.37 |
| **Secondary events (robustness)** | | | | | |
| BIP-360 first draft | 2024-09-27 | Governance | Submission of bitcoin/bips PR #1670 | 0.19 | 0.37 |
| Chaincode report | 2025-05-28 | Institutional | Authors’ announcement (*14*)† | 0.78 | 0.19 |
| Glassnode report | 2026-05-20 | Institutional | Glassnode research report (*22*) | 0.22 | 0.075 |
| **Confounding events (excluded or flagged)** | | | | | |
| Coinbase on-chain migration | 2025-11-22 | Institutional | Coinbase official blog (*47*) | — | — |
| World Quantum Day | 2026-04-14 | Observance | 14 April each year | — | — |

Attention *P* values are empirical *P* values (materials and methods, section 5); “general” refers to general quantum attention and “Bitcoin” to Bitcoin-quantum attention. Attention was not computed for the Randstorm notices. *Coincides with World Quantum Day. †Falls within the window of another event and is not identified separately.

Table S2. Robustness checks: 30-day effect of the six quantum events pooled.

| Specification | Effect (percentage points) | 90% interval (percentage points) | *P* |
|---|---|---|---|
| **Quantum events: exposed versus control** | | | |
| Main specification: keys equally weighted, strict definition, +30 days, main placebo pool, $h = 90$ | +0.008 | −0.048 to +0.107 | 0.86 |
| *Six quantum events grouped by attention* | | | |
| Two high-attention events (Willow, Google estimate) | −0.059 | −0.176 to +0.161 | 0.45 |
| Four low-attention events | +0.042 | −0.031 to +0.177 | 0.48 |
| Excluding BIP-361, which coincided with World Quantum Day (five events) | −0.004 | −0.071 to +0.113 | 0.95 |
| Willow alone | −0.217 | −0.373 to 0.000 | 0.10 |
| Google estimate alone | +0.098 | −0.058 to +0.315 | 0.40 |
| *Time window and weighting* | | | |
| +7 days | −0.017 | −0.036 to +0.010 | 0.25 |
| Coin-weighted | −0.380 | −0.820 to +0.182 | 0.21 |
| Coin-weighted, excluding keys with large transfers | −0.653 | −0.841 to −0.403 | 0.001* |
| *Definition of protective migration* | | | |
| Protective migration, mid definition | +0.004 | −0.120 to +0.178 | 0.97 |
| Protective migration, loose definition | −0.047 | −0.155 to +0.173 | 0.67 |
| Only coins held before the event | 0.000 | −0.056 to +0.092 | 0.99 |
| First migration (cumulative ≥ 50% of balance) | −0.001 | −0.067 to +0.097 | 0.98 |
| *Placebo pool and bandwidth* | | | |
| Symmetric ±30-day placebo pool | +0.013 | −0.081 to +0.114 | 0.70 |
| $h = 60$ | −0.012 | −0.075 to +0.083 | 0.77 |
| $h = 120$ | +0.007 | −0.045 to +0.113 | 0.85 |
| *By balance* | | | |
| Balance 0.01–1 BTC | +0.014 | −0.047 to +0.124 | 0.76 |
| Balance 1–10 BTC | −0.043 | −0.108 to +0.050 | 0.39 |
| Balance 10–100 BTC | −0.223 | −0.325 to −0.113 | 0.001* |
| Balance ≥ 100 BTC | +0.120 | −0.591 to +0.926 | 0.81 |
| *Other comparisons* | | | |
| Taproot group versus control | +0.110 | −0.106 to +0.445 | 0.50 |
| Negative-control outcome: transfers to exposed addresses (y0) | −0.765 | −2.42 to +0.436 | 0.38 |
| *Stricter migration definitions (supplementary text S2)* | | | |
| Sweeps to new addresses | +0.060 | +0.010 to +0.141 | 0.14† |
| Sweeps to new addresses, not later to an exchange | +0.056 | +0.005 to +0.132 | 0.16† |
| Still unspent at the freeze date | +0.021 | −0.025 to +0.100 | 0.52 |
| No exposed or exchange output in the transaction | +0.042 | −0.007 to +0.126 | 0.28 |
| *Negative controls: news days with high Bitcoin attention and low quantum attention* | | | |
| 2024-11-06 | −0.139 | −0.295 to +0.077 | 0.23 |
| 2025-08-14 | −0.002 | −0.158 to +0.215 | 1.00 |
| 2025-11-21 (concurrent with the Coinbase on-chain migration) | +0.258 | +0.102 to +0.475 | 0.07 |
| **Contrast used in the positive control** | | | |

| Specification | Effect (percentage points) | 90% interval (percentage points) | *P* |
|---|---|---|---|
| Six quantum events, uncompressed versus compressed keys (same contrast as the positive control) | −0.054 | −0.305 to +0.183 | 0.76 |
| FTX collapse (shock not aimed at particular wallets), uncompressed versus compressed keys | −0.671 | −1.62 to −0.073 | 0.15† |
| **Randstorm positive control** | | | |
| Randstorm public disclosure, +30 days (main window) | +1.73 | +0.782 to +2.33 | 0.017‡ |
| Randstorm, +7 days | +0.575 | +0.013 to +1.05 | 0.067 |
| Randstorm, wide window | +1.52 | +0.863 to +2.00 | 0.017‡ |
| Randstorm, coin-weighted | +0.848 | +0.109 to +3.05 | 0.12† |
| Randstorm, including keys without recent inflows | +0.259 | +0.157 to +0.317 | 0.033 |
| Randstorm notices (10 October), +30 days | +2.32 | +1.38 to +2.92 | 0.017‡ |
| Randstorm notices (10 October), +7 days | +0.197 | −0.365 to +0.676 | 0.40 |
| Randstorm, placebo windows starting at source dates | +1.75 | +0.672 to +2.40 | 0.020‡ |
| Randstorm, symmetric ±30-day contemporaneous placebo pool | +1.63 | +0.842 to +2.25 | 0.023‡ |
| Randstorm, contemporaneous and 2024–2026 pools merged | +1.78 | +0.837 to +2.39 | 0.011‡ |
| Randstorm, baseline from the mean of the 2024–2026 main placebo pool | +2.35 | +1.50 to +2.81 | 0.033‡ |

Unless noted otherwise: exposed group (L) versus matched control group (C), keys equally weighted, y1-strict definition, main placebo pool (29 dates), $h = 90$ days. Intervals are 90% randomization-inference intervals. Rows for the negative-control news days, FTX, and Randstorm are single-date estimates; rows grouped by attention are pooled estimates over the events listed; all other rows are pooled over the six quantum events. Rows for FTX and Randstorm estimate the baseline from the 2022–2024 contemporaneous placebo pool unless noted otherwise. Randstorm rows compare uncompressed with compressed public keys (materials and methods, section 8). *Smallest $P$ value attainable in the randomization inference (1/1,001). †Interval excludes zero while the $P$ value is not significant: the placebo distribution is not centered on zero, so the equal-tailed interval and the $P$ value computed from absolute values disagree (supplementary text S2). ‡Smallest $P$ value attainable for a single event in the placebo pool used, that is, 1/(number of placebo dates + 1): 1/30 for the quantum events and 1/60 for the contemporaneous pool used for FTX and Randstorm.

Data S1. (separate file)
Exchange proof-of-reserve addresses used to identify exchange keys, with the source URL, date, description of the evidence, and confidence for each label (materials and methods, section 3). Also included in the replication data (*51*).

Data S2. (separate file)
Keys with single-day outflows of at least 1,000 BTC that were manually audited, with labels and their sources (materials and methods, section 3). Also included in the replication data (*51*).